\documentclass[11pt,a4paper]{article}
\usepackage{jheppub}
\usepackage{amsmath,amssymb}
\usepackage{mathtools}
\usepackage{booktabs}
\usepackage{enumerate}
\usepackage{xcolor}
\usepackage{graphicx}
\usepackage{listings}
\usepackage{tikz}
\usetikzlibrary{calc,positioning}

\numberwithin{equation}{section}
\def\cF{{\cal F}}
\def\cN{{\cal N}}

\def\cG{{\cal G}}
\def\cL{{\cal L}}
\def\cM{{\cal M}}
\newcommand{\hz}{\hat z}
\newcommand{\br}[1]{\langle #1\rangle}
\newcommand{\Aut}{\text{Aut}}
\newcommand{\tr}{^{\mathsf T}}
\newcommand{\code}[1]{\texttt{#1}}

\title{Fast numerical evaluation of bosonised superamplitudes and their products from on-shell diagrams}
\author{Gabriele Dian}
\affiliation{Independent researcher}
\emailAdd{dian.gabriele@gmail.com}
\abstract{We present \code{n4ne}, a library for the exact numerical evaluation of superamplitudes and of the four-point correlator of planar $\cN=4$ super Yang--Mills in bosonised space. Using the correlator/amplitude duality, we show that the tree-level amplitude fixes the correlator up to eight loops, test the correlator at twelve and thirteen loops, and extract from it tree-level amplitudes and one-loop integrands up to ten points. We also explore numerically the positivity of the amplitudes inside the amplituhedron.
}

\begin{document}
\maketitle

\section{Introduction}\label{sec:intro}

The integrands of planar $\cN=4$ super Yang--Mills (SYM) can be constructed to high multiplicity and high loop order. Tree-level amplitudes and loop integrands follow from recursion relations~\cite{Britto:2004ap,Britto:2005fq,Drummond:2008cr,Arkani-Hamed:2010zjl}, while the integrand of the four-point correlator of half-BPS operators is known to twelve loops, and at thirteen loops from~\cite{Dian:thirteen}, thanks to its hidden permutation symmetry and to graphical rules~\cite{Eden:2011we,Eden:2012tu,Bourjaily:2016evz,He:2024cej,Bourjaily:2025iad}. In the light-like limit the correlator becomes the square of the superamplitude~\cite{Alday:2010zy,Eden:2010zz,Eden:2010ce,Eden:2011ku}, and through this relation the four-point correlator contains information on amplitudes with any number of particles~\cite{Ambrosio:2013pba,Heslop:2018zut}.

The analytic expressions involved in this relation soon become too large to manipulate, but they can still be evaluated at numerical points. For single amplitudes there are well-established tools~\cite{Bourjaily:2010wh,Bourjaily:2012gy,Bourjaily:2013mma}, but for the square of the amplitude one also needs the products of superamplitudes, which are polynomials in Grassmann variables with a very large number of components. In~\cite{He:2024hbb}, for example, the square of the tree amplitude was obtained up to fourteen points from the $f$-graphs of the correlator, because it is impractical to cancel the spurious poles in the sum of the products of BCFW terms. At a numerical point, instead, the spurious poles are not an obstacle, and the two sides of the duality can be computed independently. A natural way to deal with the Grassmann variables is {\em bosonisation}, used for NMHV amplitudes in~\cite{Arkani-Hamed:2010wgm} and for all amplitudes with the amplituhedron~\cite{Arkani-Hamed:2013jha}. In this formulation a superamplitude becomes an ordinary function of vectors $Z_i$ in a $(4{+}K)$-dimensional space and of a $K$-plane $Y$, the product of two superamplitudes becomes the star product of~\cite{Dian:2021idl}, and the correlator can also be written in this way~\cite{Eden:2017fow}.

In this paper we describe an efficient method to evaluate these objects exactly at a point of bosonised space, and a library, \code{n4ne}, that implements it. The library evaluates the tree-level superamplitudes $A_{n,k}$ and the one-loop integrands $\cL_{n,k}$ in all N$^k$MHV sectors, the products $A_{n,k_1}\star A_{n,k_2}$ and $\cL_{n,k_1}\star A_{n,k_2}$, and the integrand of the four-point correlator, both at a generic point and on light-like polygons. The calculations are done in a prime field~\cite{vonManteuffel:2014ixa,Peraro:2016wsq}, so that there are no rounding errors, and rational values can be reconstructed.

The method is based on a simple observation of~\cite{Dian:2021idl}, namely that in momentum twistor space every on-shell diagram in the BCFW expansion of a tree amplitude localises on a single matrix $C_\sigma$, with one column for each particle. The product of two diagrams is then simply obtained by stacking their matrices, and in bosonised space it becomes the fourth power of a determinant,
\begin{align}
A_{n,k_1}\star A_{n,k_2}=\sum_{\sigma,\tau}s_\sigma s_\tau\,\det\!\left[\begin{pmatrix}C_\sigma\\C_\tau\end{pmatrix}w\tr\right]^4\ ,
\end{align}
where $w$ contains the components of the $Z_i$ along $Y$, and $s_\sigma$, $s_\tau$ are rational functions of the projected twistors. Thus no algebra in Grassmann variables or expansion of brackets is needed. For one-loop integrands we use an expansion in quadruple cuts close to the chiral boxes of~\cite{Bourjaily:2013mma}, and we write the leading singularities, including those of the four-mass boxes, in the same form as the trees. As an example, the product $A_{12,3}\star A_{12,3}$, a sum over more than a million pairs of diagrams, takes about $0.2$ seconds on one core.

In the first application we use the square of the tree amplitude to constrain the correlator. In the maximal light-like limit, where all the $4+\ell$ points form a polygon, the duality relates the $\ell$-loop correlator to the tree amplitudes at $n=4+\ell$ points. We show that this determines all the coefficients of the correlator up to eight loops, while at nine loops it leaves at most $110$ of their combinations free. Four of these correspond to $f$-graphs whose light-like limit vanishes, while the other $106$ are, as we find numerically, the first linear relations among planar $f$-graphs that hold in four dimensions. At sixteen points the same relation distinguishes between two values that have been given for a coefficient of the twelve-loop correlator~\cite{Bourjaily:2025iad,Dian:thirteen}, and at seventeen points it confirms the thirteen-loop correlator of~\cite{Dian:thirteen}, up to the combinations of coefficients to which it is not sensitive. Finally, with a different component of the superamplitudes, we reproduce the light-like limits of the five-point correlator, recently computed up to three loops~\cite{Bargheer:2026mhv}, that involve only trees and one-loop integrands.

In the second application we go in the opposite direction and extract the individual amplitudes from the correlator, extending the six- and seven-point results of Heslop and Tran~\cite{Heslop:2018zut} to eight, nine and ten points, at tree level and at one loop, for all $k$. As in~\cite{Heslop:2018zut} we expand the amplitudes in Yangian invariants with constant coefficients. The key observation is that the equations are linear in the products of these coefficients, which gives all the solutions at once if the products of the invariants are linearly independent, and otherwise reduces the problem to conditions on the rank of some matrices. The cyclic symmetry of the trees is assumed at nine and ten points, while at eight points it comes out as a result. We find that the amplitudes are determined up to rescalings that leave the products invariant, and the one-loop integrands up to the exchange of the MHV and $\overline{\text{MHV}}$ sectors. For the latter we need the correlator at one more loop, where we use a set of cuts in which the two-loop integrands do not appear, so that the ansatz of~\cite{Heslop:2018zut} for them is not needed. These results are numerical, and they hold in the space of functions described in section~\ref{sec:extraction}.

Finally, we explore the amplitudes as functions on the amplituhedron~\cite{Arkani-Hamed:2013jha,Arkani-Hamed:2014dca}. With exact values and with derivatives computed by backpropagation we study the sign of amplitudes and products, their local minima, and a convexity property that would follow from a dual-volume formula with a positive measure, for which we find explicit counterexamples at $k=2$ and $3$.

This paper is structured as follows. We discuss the amplitudes in section~\ref{sec:amplitudes}, the correlator in section~\ref{sec:correlator} and the library in section~\ref{sec:library}. The two applications are in sections~\ref{sec:constraints} and~\ref{sec:extraction}, the numerical experiments on the amplituhedron in section~\ref{sec:positivity}, and we conclude in section~\ref{sec:conclusions}. The appendices contain more technical material.

\section{Superamplitudes in bosonised space}\label{sec:amplitudes}

\subsection{Localised on-shell diagrams}

We describe the kinematics of $n$ particles with momentum supertwistors~\cite{Hodges:2009hk,Mason:2009qx} $(z_i|\chi_i)$, $i=1,\dots,n$, where $z_i$ has four bosonic components and $\chi_i^A$, $A=1,\dots,4$, are fermionic. The point $x_a$ of dual space corresponds to the line $(z_{a-1}z_a)$, and we write
\begin{align}
x_{ab}^2 = \br{a{-}1\,a\,b{-}1\,b}\ , \label{eq:x2}
\end{align}
where $\br{abcd}=\det(z_a,z_b,z_c,z_d)$. The factors that relate this to the usual distance cancel in all the functions of conformal weight zero, while the other functions are treated as homogeneous functions of the twistors. We denote by $A_{n,k}$ the tree-level N$^k$MHV superamplitude divided by the MHV one, so that $A_{n,0}=1$, and $A_{n,k}=0$ unless $0\le k\le n-4$ or $n=3$, $k=0$.

The BCFW recursion~\cite{Britto:2004ap,Britto:2005fq,Drummond:2008cr,Arkani-Hamed:2010zjl} gives $A_{n,k}$ as a sum of products of $R$-invariants of shifted twistors,
\begin{align}
A_{k}(1,\dots,n)=A_{k}(1,\dots,n{-}1)+\sum_{j=2}^{n-3}\sum_{k_L+k_R=k-1}&[j\ j{+}1\ n{-}1\ n\ 1]\, A_{k_L}(1,\dots,j,I_j)\nonumber\\[-1ex]
&\times A_{k_R}(I_j,j{+}1,\dots,n{-}1,\hat n_j)\ , \label{eq:bcfw}
\end{align}
with $I_j=(j\,j{+}1)\cap(n{-}1\,n\,1)$, $\hat n_j=(n\,n{-}1)\cap(j\,j{+}1\,1)$ and $(ab)\cap(cde)=z_a\br{bcde}-z_b\br{acde}$. The $R$-invariant~\cite{Drummond:2008vq,Mason:2009qx} is
\begin{align}
[abcde]=\frac{\delta^{4}\big(\chi_a\br{bcde}+\chi_b\br{cdea}+\chi_c\br{deab}+\chi_d\br{eabc}+\chi_e\br{abcd}\big)}{\br{abcd}\br{bcde}\br{cdea}\br{deab}\br{eabc}}\ . \label{eq:R}
\end{align}
The intersections in~\eqref{eq:bcfw} are linear combinations of the external twistors, and the same combinations apply to the $\chi$'s. We can therefore write the argument of every $\delta^4$ in terms of the original $\chi_i$, and every term of the recursion takes the form
\begin{align}
A_{n,k}=\sum_{\sigma} s_\sigma(z)\ \delta^{4k}\big(C_\sigma(z)\,\chi\big)\ ,\qquad C_\sigma\, z=0\ , \label{eq:terms}
\end{align}
where $C_\sigma$ is a $k\times n$ matrix, $s_\sigma$ is a rational function of the four-brackets, and $\delta^{4k}(C\chi)=\prod_{A}\prod_{\alpha}\sum_iC_{\alpha i}\chi^A_i$. In the language of~\cite{Arkani-Hamed:2012zlh}, $C_\sigma$ is the point of the Grassmannian on which the on-shell diagram $\sigma$ localises, and $s_\sigma$ is the measure evaluated there. The sum has $N(n{-}3,k{+}1)$ terms, where $N(m,q)=\frac1m\binom mq\binom m{q-1}$ are the Narayana numbers~\cite{Arkani-Hamed:2012zlh,Karp:2017ouj}.

Note that in~\eqref{eq:terms} the columns of all the matrices are labelled by the external particles, so that the diagrams of any two amplitudes with the same $n$ are written in the same variables. Since $\delta^4$ is even, the product of two terms is then obtained by stacking the two matrices~\cite{Dian:2021idl},
\begin{align}
\delta^{4k_1}(C_\sigma\chi)\ \delta^{4k_2}(C_\tau\chi)=\delta^{4(k_1+k_2)}\!\left(\begin{pmatrix}C_\sigma\\ C_\tau\end{pmatrix}\chi\right)\ . \label{eq:stack}
\end{align}

\subsection{Bosonised space}

A superamplitude is a polynomial in the $4n$ variables $\chi_i^A$, which the bosonisation of~\cite{Arkani-Hamed:2010wgm,Arkani-Hamed:2013jha} replaces with an ordinary function. More precisely, a function of degree $4K$ in $\chi$ becomes a function of $n$ vectors $Z_i$ with $4+K$ components and of a $K$-plane $Y$, given by $K$ vectors $Y_1,\dots,Y_K$ in the same space. In terms of the $(4{+}K)$-brackets the $R$-invariant becomes, for example,
\begin{align}
[abcde]\ \to\ \frac{\br{abcde}^4}{\br{Yabcd}\br{Ybcde}\br{Ycdea}\br{Ydeab}\br{Yeabc}}\ . \label{eq:Rbos}
\end{align}

For a numerical evaluation it is more convenient to work directly with~\eqref{eq:terms}. We choose four vectors $E_1,\dots,E_4$ with $\det(Y_1,\dots,Y_K,E_1,\dots,E_4)=1$, and decompose
\begin{align}
Z_i=\sum_{a=1}^{K}w_{ai}\,Y_a+\sum_{\mu=1}^{4}\hz_{i\mu}\,E_\mu\ . \label{eq:frame}
\end{align}
Then $\br{Y ijkl}=\br{\hz_i\hz_j\hz_k\hz_l}$, so that $\hz_i$ are the twistors obtained by projecting through $Y$. The bosonised function is the coefficient that we find by substituting
\begin{align}
z_i\to\hz_i\ ,\qquad \chi_i^A\to\sum_{a=1}^K w_{ai}\,\eta_a^A \label{eq:chi}
\end{align}
and extracting the component $\prod_{A,a}\eta^A_a$, which is the only one of degree $4K$. Since $C\chi\to(Cw\tr)\eta$ and the four values of $A$ give the same determinant,
\begin{align}
\delta^{4K}(C\chi)\ \to\ \det\big(C\,w\tr\big)^4\ . \label{eq:det4}
\end{align}
For $K=1$ the Laplace expansion of the five-bracket reproduces~\eqref{eq:Rbos}. The substitution~\eqref{eq:chi} is a homomorphism, i.e., it can be applied to each factor of a product before multiplying. Together with~\eqref{eq:stack} this gives
\begin{align}
\boxed{\ \big(A_{n,k_1}\star A_{n,k_2}\big)(Z,Y)=\sum_{\sigma,\tau}s_\sigma(\hz)\,s_\tau(\hz)\ \det\!\left[\begin{pmatrix}C_\sigma(\hz)\\ C_\tau(\hz)\end{pmatrix}w\tr\right]^4\ ,\ } \label{eq:product}
\end{align}
with $K=k_1+k_2$. Here $\star$ denotes the bosonised image of the product of the two superamplitudes. It coincides with the star product of~\cite{Dian:2021idl}, whose general definition is a sum over partitions of the brackets. For the terms of~\eqref{eq:terms} the condition $C\hz=0$ allows us to write the rows of $C$ as combinations of five-term identities, so that $\det(Cw\tr)$ is a linear combination of $(4{+}K)$-brackets, and the sum over partitions reassembles the determinant of the stacked matrix. Note that our normalisation is fixed by~\eqref{eq:det4}. If instead the bosonisation is defined with an integral over auxiliary Grassmann variables~\cite{Arkani-Hamed:2013jha,Dian:2021idl}, there is in addition a numerical factor that depends only on $K$.
\begin{itemize}
\item Both factors live in the same bosonised space, so that the right-hand side cannot be computed from the values of the two amplitudes in their own spaces.
\item The value does not depend on the choice of the $E_\mu$. Adding to $E_\mu$ a combination of the $Y_a$ changes $w\tr$ by a term $\hz M$, which drops out because $C\hz=0$. Under a change of basis of $Y$ the function has weight $-(K+4)$, i.e., $Y\to GY$ multiplies it by $\det(G)^{-(K+4)}$.
\item It has weight zero in each $Z_i$.
\end{itemize}

When $K=n-4$ the function is maximally nilpotent. In this case all the matrices have their rows in the $(n{-}4)$-dimensional space orthogonal to $\hz$, and the dependence on $w$ is a common factor. The ratio of any such function to the $\overline{\text{MHV}}$ amplitude $A_{n,n-4}$, which is a single term, depends only on $\hz$. In particular
\begin{align}
\frac{\sum_kA_{n,k}\star A_{n,n-4-k}}{A_{n,n-4}}=\sum_{\sigma,\tau}\frac{s_\sigma s_\tau\,\det\!\big[(C_\sigma;C_\tau)_S\big]^4}{s_0\,\det\!\big[(C_0)_S\big]^4}\ , \label{eq:top}
\end{align}
where $(s_0,C_0)$ is the single term of $A_{n,n-4}$ and the subscript $S$ selects any $n-4$ columns with a nonvanishing minor.

\subsection{The recursion in projected variables}\label{sec:projected}

In a numerical evaluation we do not need the matrices $C_\sigma$, but only $C_\sigma w\tr$. We therefore run the recursion on the $4+K$ numbers $(\hz_i,w_i)$ attached to each particle. All operations in~\eqref{eq:bcfw} are linear combinations of twistors with coefficients that depend on $\hz$ only, so each new row comes out directly as the $K$ numbers
\begin{align}
(Cw\tr)_{\alpha a}=\sum_iC_{\alpha i}w_{ai}\ .
\end{align}
At fixed $K$ the cost of a row is then independent of $n$. For the maximally nilpotent sector we use~\eqref{eq:top}, with $S$ the last $n-4$ columns.

The number of pairs $(\sigma,\tau)$ grows quickly. The product $A_{14,3}\star A_{14,3}$, for example, already has $24{,}502{,}500$ of them. For each term $\sigma$ of the smaller factor let $M_\sigma=(B_\sigma\ D_\sigma)$ be its $k_1\times K$ matrix, with the columns permuted such that the square matrix $B_\sigma$ is invertible. (If the rank of $M_\sigma$ is smaller than $k_1$, all its products vanish and the term is dropped.) Up to a sign, the determinant of the stack is then
\begin{align}
\det\begin{pmatrix}M_\sigma\\M_\tau\end{pmatrix}=\pm\det B_\sigma\ \det(M_\tau H_\sigma)\ ,\qquad H_\sigma=\begin{pmatrix}-B_\sigma^{-1}D_\sigma\\ \mathbf 1\end{pmatrix}\ .
\end{align} We go through the terms $\tau$ along the tree of the recursion, where terms that share their first factors share their first rows, and reduce these rows only once. When the rows collected so far are linearly dependent, all the terms below vanish and are skipped. Many products of two on-shell diagrams indeed vanish identically~\cite{Dian:2021idl}, and for the maximal products at sixteen and seventeen points this concerns about two thirds of the pairs.

\subsection{One-loop integrands}\label{sec:oneloop}

Let $\cL_{n,k}(\ell)$ be the integrand of the one-loop N$^k$MHV amplitude divided by the MHV tree, at the loop line $\ell=(AB)$. It has weight $-4$ in $(AB)$, and we write
\begin{align}
\br{\ell\,a}:=\br{A\,B\,a{-}1\,a}
\end{align}
for the inverse propagators. Here we use that $\cL_{n,k}$ is a rational function of $\ell$ whose only poles are simple poles at $\br{\ell\,a}=0$. For each choice of four propagators, $b=(a_1,a_2,a_3,a_4)$, there are two lines $\ell_1,\ell_2$ on which all four vanish~\cite{Britto:2004nc}. Denote by
\begin{align}
S_{b,i}=\br{\ell\,a_1}\br{\ell\,a_2}\br{\ell\,a_3}\br{\ell\,a_4}\,\cL_{n,k}(\ell)\,\Big|_{\ell=\ell_i}
\end{align}
the value of the integrand on the cut, without the cut propagators. We evaluate the integrand as
\begin{align}
\boxed{\ \cL_{n,k}(\ell)=\sum_{b}\sum_{i=1,2}\frac{S_{b,i}}{\br{\ell\,a_1}\br{\ell\,a_2}\br{\ell\,a_3}\br{\ell\,a_4}}\ \frac12\left[1+\frac{e_b(\ell)}{e_b(\ell_i)}\right]\ ,\ } \label{eq:oneloop}
\end{align}
with
\begin{align}
e_b(\ell)=\frac{\epsilon(X,a_1,a_2,a_3,a_4,\ell)}{(X\ell)}\ .
\end{align}
Here lines are represented by their six Pl\"ucker coordinates, $\epsilon$ is the $6\times6$ determinant, $(X\ell)$ is the four-bracket of the two lines and $X$ is an arbitrary auxiliary line. This is close to the chiral box expansion of~\cite{Bourjaily:2013mma}, see also~\cite{Bourjaily:2015jna}, with a different choice of the functions that distinguish the two solutions. Note that in this form the infrared-divergent part does not need a separate term, because it is contained in the scalar boxes. The values of $e_b$ on the two solutions are, up to a sign, the Jacobians of the four cut conditions,
\begin{align}
e_b(\ell_i)=-J_b(\ell_i)\ ,\qquad J_b(\ell_1)=-J_b(\ell_2)\ , \label{eq:epsJ}
\end{align}
with $J_b$ given in appendix~\ref{app:oneloop}. The square bracket divided by two is thus equal to one on one solution and to zero on the other. By~\eqref{eq:epsJ} it is also regular when $X$ is one of the lines of the box.

An important property of this formula is that it does not depend on $X$. To show this, we introduce the residues $R_{b,i}=S_{b,i}/J_b(\ell_i)$ of the integrand as a differential form, and their average $\rho_b=\frac12(R_{b,1}+R_{b,2})$, which is antisymmetric in the four propagators. The part of~\eqref{eq:oneloop} that depends on $X$ is
\begin{align}
-\sum_b\frac{\rho_b\ \epsilon(X,a_1,a_2,a_3,a_4,\ell)}{(X\ell)\,\br{\ell\,a_1}\br{\ell\,a_2}\br{\ell\,a_3}\br{\ell\,a_4}}\ .
\end{align}
Let us now consider the triple cut $\br{\ell\,a_1}=\br{\ell\,a_2}=\br{\ell\,a_3}=0$. The residue of the integrand there is a one-form on a conic, whose poles are at the zeros of the other propagators. When two of the three lines intersect the conic degenerates into two lines, and the residues at their common point cancel. The sum of the residues therefore vanishes,
\begin{align}
\sum_{d\neq a_1,a_2,a_3}\rho_{a_1a_2a_3d}=0\ . \label{eq:triple}
\end{align}
We take the difference of the $X$-dependent parts for two lines $X$ and $Y$. The antisymmetrisation of the seven vectors $X,Y,a_1,\dots,a_4,\ell$ of a six-dimensional space vanishes, and by contracting it with $\ell$, which satisfies $(\ell\ell)=0$, we obtain
\begin{align}
&(Y\ell)\,\epsilon(X,a_1,\dots,a_4,\ell)-(X\ell)\,\epsilon(Y,a_1,\dots,a_4,\ell)\nonumber\\
&\hspace{3cm}=\sum_{t=1}^4(-1)^{t+1}\br{\ell\,a_t}\ \epsilon(X,Y,\dots,\widehat{a_t},\dots,\ell)\ .
\end{align}
Each term cancels one propagator. The coefficient of the three that are left is the sum in~\eqref{eq:triple}, and the difference is zero.

It remains to show that~\eqref{eq:oneloop} is complete. To see this, we choose for $X$ one of the external lines, say $x_1$. The odd part of a box that does not contain $x_1$ is then a parity-odd pentagon,
\begin{align}
\frac{\epsilon(x_1,a_1,a_2,a_3,a_4,\ell)}{\br{\ell\,1}\br{\ell\,a_1}\br{\ell\,a_2}\br{\ell\,a_3}\br{\ell\,a_4}}\ ,
\end{align}
and the odd part of the boxes that contain $x_1$ vanishes. We obtain the expansion in $\binom n4$ boxes and $\binom{n-1}4$ pentagons of~\cite[eq.~(2.13)]{Bourjaily:2017wjl}. These functions are linearly independent. Indeed, on the cut of a box without $x_1$ only that box and one pentagon contribute, with equal and with opposite values on the two solutions, respectively, and once these coefficients are known the cuts of the remaining boxes determine their coefficients. They also span the integrands with the poles given above, because such an integrand is a polynomial of degree $n-4$ in $\ell$ divided by the product of the $n$ propagators, and the polynomials of this degree on the quadric $(\ell\ell)=0$ form a space of dimension
\begin{align}
\binom{n+1}5-\binom{n-1}5=\binom n4+\binom{n-1}4\ .
\end{align}

\begin{figure}[t]
\centering
\begin{tikzpicture}[scale=0.92,every node/.style={font=\small}]
\begin{scope}
\coordinate (a) at (0,0); \coordinate (b) at (2,0); \coordinate (c) at (2,-2); \coordinate (d) at (0,-2);
\draw[thick] (a)--(b)--(c)--(d)--cycle;
\foreach \p/\ang in {a/135,b/45,c/-45,d/-135}{
  \draw[thick] (\p)--++(\ang+22:0.95); \draw[thick] (\p)--++(\ang-22:0.95);
  \draw[thick,fill=black!12] (\p) circle (0.3);
  \foreach \e in {-9,0,9}{\fill (\p)++(\ang+\e:0.75) circle (0.022);} }
\node at (1,0.32) {$x_{a_2}$}; \node at (2.42,-1) {$x_{a_3}$}; \node at (1,-2.32) {$x_{a_4}$}; \node at (-0.42,-1) {$x_{a_1}$};
\node at (1,-1) {$\ell$};
\end{scope}
\begin{scope}[shift={(5.4,-1)}]
\draw[thick,blue!60!black] (-0.7,0)--(7.6,0) node[right]{$\ell$};
\foreach \x/\t in {0.4/1,2.6/2,4.6/3,6.6/4}{
  \draw[thick] (\x-0.45,-1.15)--(\x+0.45,1.15);
  \fill (\x-0.38,-0.97) circle (0.055); \fill (\x+0.38,0.97) circle (0.055);
  \fill[blue!60!black] (\x,0) circle (0.075);
  \node[below right] at (\x+0.02,0.0) {$\alpha_\t$};
  \node[left] at (\x-0.40,-0.97) {$z_{a_\t-1}$}; \node[right] at (\x+0.38,0.97) {$z_{a_\t}$}; }
\end{scope}
\end{tikzpicture}
\caption{Left: a box, with a tree amplitude at each corner and the propagators labelled by the dual points. Right: on the quadruple cut the loop line $\ell$ meets the four lines $x_{a_t}=(z_{a_t-1}z_{a_t})$ in the points $\alpha_t$. The corner between $x_{a_t}$ and $x_{a_{t+1}}$ is the tree amplitude of the twistors $\alpha_t,z_{a_t},\dots,z_{a_{t+1}-1},\alpha_{t+1}$, and each linear relation among the four collinear points gives a row of $C$.}
\label{fig:box}
\end{figure}
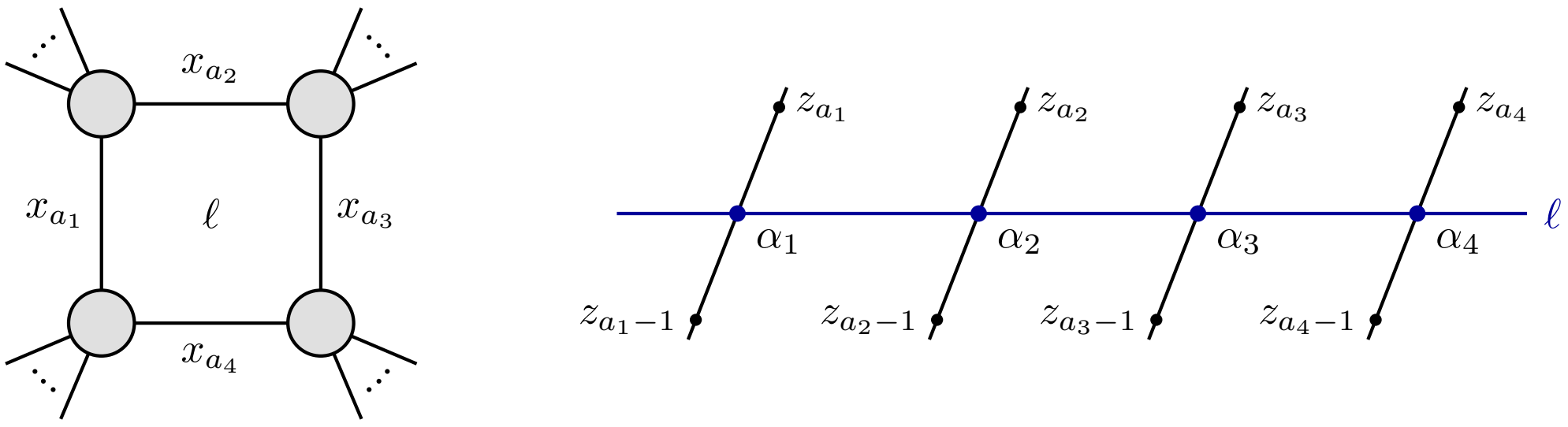

By unitarity the residue $R_{b,i}$ is a {\em leading singularity}, i.e., a product of four tree amplitudes summed over the states of the cut lines. In momentum twistors this has a simple form, shown in figure~\ref{fig:box}. On the cut the line $\ell$ meets each line $(a_t{-}1\,a_t)$ in a point $\alpha_t$. The corner with the particles $a_t,\dots,a_{t+1}-1$ is the tree amplitude
\begin{align}
A\big(\alpha_t,\,a_t,\,a_t{+}1,\,\dots,\,a_{t+1}{-}1,\,\alpha_{t+1}\big)\ .
\end{align}
The four points $\alpha_t$ lie on one line. Each linear relation among them annihilates the bosonic twistors and becomes a row of $C$ through the corresponding combination of the $\chi$'s. Hence
\begin{itemize}
\item if the four points are distinct there are two relations and two rows, and the box contributes from $k=2$. Both solutions of every four-mass box are of this kind;
\item if $\ell$ passes through one external twistor two of the points coincide, and there is one row, the one of an $R$-invariant;
\item if $\ell$ passes through two of them there is no relation, and the box contributes from $k=0$.
\end{itemize}
The remaining rows come from the four trees. Thus each contribution is again of the form~\eqref{eq:terms}, now with a number of terms given by the products of the numbers of diagrams at the corners. The explicit formulae are given in appendix~\ref{app:oneloop}. The bosonised value of $\cL_{n,k}$ follows from~\eqref{eq:det4}, and that of the products $\cL_{n,k}\star A_{n,k'}$ from~\eqref{eq:product}.

Finally, the two solutions $\ell_{1,2}$ of a four-mass box involve a square root, which over a finite field may not exist. In that case we compute in the quadratic extension of the field, whose conjugation exchanges the two solutions, so that the sum of their contributions to~\eqref{eq:oneloop} is an element of the original field.

\section{The four-point correlator}\label{sec:correlator}

\subsection{\texorpdfstring{$f$}{f}-graphs}

The $\ell$-loop integrand of the correlator of four operators $\mathrm{tr}(\phi^2)$ can be computed with $\ell$ insertions of the chiral Lagrangian~\cite{Eden:2011yp}. Suitably normalised it is a function $\cF^{(\ell)}(x_1,\dots,x_{4+\ell})$ with $\ell\ge1$, which is symmetric under all permutations of its $N=4+\ell$ points~\cite{Eden:2011we}, and in the planar limit it can be expanded as~\cite{Eden:2011we,Eden:2012tu,Bourjaily:2016evz}
\begin{align}
\cF^{(\ell)}=\sum_G c_G\,f_G\ ,\qquad f_G=\frac1{|\Aut(G)|}\sum_{\sigma\in S_N}\frac{\prod_{(ij)\in N(G)}x^2_{\sigma_i\sigma_j}}{\prod_{(ij)\in D(G)}x^2_{\sigma_i\sigma_j}}\ . \label{eq:F}
\end{align}
An $f$-graph $G$ has a set $D(G)$ of denominator edges, which form a connected planar graph,\footnote{Except at one loop, where the only $f$-graph is the complete graph on five points.} and a multiset $N(G)$ of numerator edges, such that at each vertex the number of the former exceeds the number of the latter by four. The coefficients $c_G$ are rational numbers, and they are known to twelve loops~\cite{Eden:2012tu,Bourjaily:2015bpz,Bourjaily:2016evz,He:2024cej,Bourjaily:2025iad}, and at thirteen loops from~\cite{Dian:thirteen}.

\subsection{The correlator in bosonised space}

The function $\cF^{(\ell)}$ determines a component of a larger object, the Born-level correlator of $N$ stress-tensor multiplets, namely the one that is maximally nilpotent~\cite{Eden:2011we,Eden:2011yp,Eden:2011ku}. Its bosonisation was given in~\cite{Eden:2017fow}, where the points become $N$ lines $X_i\in{\rm Gr}(2,2N)$ and the plane $Y$ is an element of ${\rm Gr}(2N{-}4,2N)$. Then~\cite[eq.~(27)]{Eden:2017fow}
\begin{align}
\cG_N(X,Y)=\br{X_1X_2\cdots X_N}^4\ \cF^{(N-4)}\big(x^2_{ij}\to\br{Y X_iX_j}\big)\ , \label{eq:corr}
\end{align}
where $\br{X_1\cdots X_N}$ is the determinant of the $2N$ vectors that span the lines. For example, at one loop
\begin{align}
\cG_5(X,Y)=\frac{\br{X_1X_2X_3X_4X_5}^4}{\prod_{i<j}\br{YX_iX_j}}\ .
\end{align}
To evaluate~\eqref{eq:corr} we compute the $2N\times2N$ determinant, project the lines through $Y$ as in~\eqref{eq:frame}, compute the $\binom N2$ four-brackets, and use them in the sum over $f$-graphs.

The expensive step is the sum over the $N!$ labellings in~\eqref{eq:F}. We assign the labels to the vertices of $G$ one at a time, and add together all the partial labellings that agree on the set of labels already used and on the labels of those vertices that still have a neighbour without a label. The number of these vertices controls the cost, and it is small in a suitable order (see appendix~\ref{app:labellings}). At $N=13$ this is about $80$ times faster than the direct sum.

\subsection{Light-like limits}

When consecutive points of a polygon become light-like separated, the correlator becomes the square of the amplitude~\cite{Alday:2010zy,Eden:2010zz,Eden:2010ce,Eden:2011ku}. Consider the limit $x_{a\,a+1}^2\to0$, $a=1,\dots,n$, and define
\begin{align}
\xi^{(n)}=\prod_{a=1}^nx^2_{a\,a+1}\,x^2_{a\,a+2}\ ,\qquad H_n^{(\ell)}=\lim_{x^2_{a\,a+1}\to0}\xi^{(n)}\cF^{(n-4+\ell)}\ , \label{eq:H}
\end{align}
where the indices are understood modulo $n$, the remaining $\ell$ points are generic, and $n+\ell\ge5$. The function $H^{(\ell)}_n$ is given by the $\ell$-loop part of the square of the $n$-point superamplitude~\cite{Eden:2010ce,Eden:2011ku,Ambrosio:2013pba,Heslop:2018zut},
\begin{align}
2A_{n,n-4}\,H_n^{(\ell)}=\sum_{k=0}^{n-4}\ \sum_{\ell_L\cup\ell_R}\cL_{n,k}(\ell_L)\,\cL_{n,n-4-k}(\ell_R)\ , \label{eq:duality}
\end{align}
where the second sum is over all the ways of distributing the $\ell$ labelled loop variables between the two factors, $\cL_{n,k}$ without loop variables is the tree $A_{n,k}$, and the integrands are symmetric in the loop variables, i.e., the $\ell$-loop amplitude is $\frac1{\ell!}$ times the integral of $\cL_{n,k}(\ell_1,\dots,\ell_\ell)$. At tree level and at one loop this gives
\begin{align}
2A_{n,n-4}\,H^{(0)}_n&=\sum_{k=0}^{n-4}A_{n,k}\,A_{n,n-4-k}\ , \label{eq:LL0}\\
A_{n,n-4}\,H^{(1)}_n&=\sum_{k=0}^{n-4}\cL_{n,k}\,A_{n,n-4-k}\ . \label{eq:LL1}
\end{align}
These relations hold for superamplitudes, and hence for their bosonised images. Note that all the products in them have $K=n-4$, so that both sides of~\eqref{eq:LL0} and~\eqref{eq:LL1}, once divided by $A_{n,n-4}$, are functions of the projected twistors and of the projected loop line only, as in~\eqref{eq:top}. The same polygon and loop lines, projected through $Y$, must be used on both sides.

In the limit~\eqref{eq:H} a labelling of an $f$-graph contributes only if the $n$ pairs of consecutive labels are denominator edges. The sum over labellings thus becomes a sum over the $n$-cycles of $D(G)$, traversed in the $2n$ possible ways. For $\ell=0$ the cycles are Hamiltonian, i.e., they pass through all vertices. A numerator edge never joins two vertices that are joined by a denominator edge, so every such cycle contributes. We enumerate the cycles, and for $\ell>0$ we also sum over the labels of the remaining $\ell$ vertices.

\section{The library}\label{sec:library}

The formulae of the previous sections are implemented in the library \code{n4ne}~\cite{Dian:n4ne}. The functions are called from Python, while the numerical work is done by compiled code in C++. It requires Python 3.9, \code{numpy} and a C++ compiler with OpenMP, and is installed with \code{pip install .} in the directory of the source.

\subsection{Functions and conventions}

The following program verifies the duality~\eqref{eq:LL0} and~\eqref{eq:LL1} for $n=8$ at a random point of bosonised space.
\begin{lstlisting}
import random
from n4ne import (tree, squared, polygon_distances, polygon_limit,
                  published_fgraphs)

p, n = 2147483647, 8
matrix = lambda a, b: [[random.randrange(p) for _ in range(b)]
                       for _ in range(a)]
Z, Y, AB = matrix(n, n), matrix(n - 4, n), matrix(2, n)
A = tree(Z, Y, p)                                  # A_{8,4}

# trees and the four-loop correlator
x2 = polygon_distances(Z, Y, p)
H = polygon_limit(x2, n, published_fgraphs(4), p)
print(squared(Z, Y, p) == 2 * A * H % p)

# one-loop integrands and the five-loop correlator
x2 = polygon_distances(Z, Y, p, loop=AB)
H = polygon_limit(x2, n + 1, published_fgraphs(5), p, k=n)
print(squared(Z, Y, p, loop=AB) == 2 * A * H % p)
\end{lstlisting}
Here \code{squared} is the sum over $k$ of the products $A_{8,k}\star A_{8,4-k}$, all evaluated in the same bosonised space with $K=4$. The factor of two in the last line is that of~\eqref{eq:duality}, since the loop variable can be in either factor. Note that the external twistors enter the correlator only through their projection by $Y$, from which \code{polygon\_distances} computes the $x_{ab}^2$.

The main functions are listed in table~\ref{tab:functions}. The arguments are lists or arrays of integers or rational numbers. $Z$ contains $n$ vectors of length $K+4$ and $Y$ contains $K$ of them, with $0\le K\le n-4$, while the loop line is given by two more. For the correlator, $X$ contains $N$ pairs of vectors of length $2N$, and $Y$ contains $2N-4$ vectors. The distances \code{x2} are given as a dictionary, whose keys are the pairs $(i,j)$ with $0\le i<j$. On a light-like polygon the pairs of consecutive points are left out, and the free points come last. The argument $p$ is an odd prime below $2^{62}$, or below $2^{31}$ for the correlator. All amplitudes are divided by the MHV tree, and the normalisations are those of~\eqref{eq:det4}, \eqref{eq:oneloop} and~\eqref{eq:corr}. Furthermore, several points can be evaluated with one call and on several cores.

\begin{table}[t]
\centering
\small
\begin{tabular}{@{}lll@{}}
\toprule
function & value & equation\\
\midrule
\code{tree(Z, Y, p)} & $A_{n,K}$ & \eqref{eq:det4}\\
\code{tree(Z, Y, p, loop=AB)} & $\cL_{n,K}$ & \eqref{eq:oneloop}\\
\code{product(Z, Y, k1, p)} & $A_{n,k_1}\star A_{n,K-k_1}$ & \eqref{eq:product}\\
\code{product(Z, Y, k1, p, loop=AB)} & $\cL_{n,k_1}\star A_{n,K-k_1}$ & \eqref{eq:product}\\
\code{squared(Z, Y, p)} & $\sum_kA_{n,k}\star A_{n,K-k}$ & \\
\code{squared(Z, Y, p, loop=AB)} & $2\sum_k\cL_{n,k}\star A_{n,K-k}$ & \\
\code{correlator(X, Y, graphs, p)} & $\cG_N$ & \eqref{eq:corr}\\
\code{fgraph\_sum(x2, N, graphs, p)} & $\cF^{(N-4)}$ at given $x_{ij}^2$ & \eqref{eq:F}\\
\code{polygon\_limit(x2, N, graphs, p, k)} & $\lim\xi^{(k)}\cF^{(N-4)}$ on a $k$-gon & \eqref{eq:H}\\
\code{polygon\_distances(Z, Y, p, loop=AB)} & the $x_{ij}^2$ of the polygon and the loop line & \eqref{eq:x2}\\
\code{graph\_values(x2, N, graphs, p, k)} & the values of the single $f$-graphs & \eqref{eq:F}, \eqref{eq:H}\\
\code{published\_fgraphs(L)} & the $f$-graphs of the correlator, $L\le8$ & \\
\code{read\_fgraphs(file)} & $f$-graphs in the published formats & \\
\code{gradient(Z, Y, k1)} & \code{product} and its derivatives, real $Z$, $Y$ & sec.~\ref{sec:positivity}\\
\code{over\_Q(f)} & rational value of the function $f$ of $p$ & \\
\bottomrule
\end{tabular}
\caption{The main functions of the library.}
\label{tab:functions}
\end{table}

The nonzero coefficients of the correlator up to eight loops are contained in the package. The files at higher loops, and the lists of the candidate $f$-graphs with vanishing coefficient, which we need in section~\ref{sec:constraints}, can be downloaded and read with \code{read\_fgraphs}. The correlator at a generic point is limited to $N\le15$ and the light-like limits to $N\le31$, but the practical limit is the time needed. The calculations at sixteen and seventeen points of section~\ref{sec:n1617} use dedicated programs, which are part of the source.

\subsection{Exact arithmetic}

With the exception of the function \code{gradient} (section~\ref{sec:positivity}), all calculations are done in exact arithmetic in $\mathbb Z/p$, so that there are no rounding errors and no numerical instabilities due to the spurious poles of the individual on-shell diagrams. When a rational value is needed, \code{over\_Q(f)} combines the values at several primes with the Chinese remainder theorem, reconstructs the fraction, and accepts it if it reproduces the values at two further primes. This is a proof only when a bound on the size of the numerator and the denominator is known (see also appendix~\ref{app:modp}).

If a denominator vanishes at the chosen point the library stops with an error. Note that this can happen at points with small integer coordinates, even when the amplitude is finite, because of the spurious poles.

\subsection{Checks}

The checks of the library are summarised in table~\ref{tab:checks}. We have compared it with expressions and programs that do not share any code with it.
\begin{itemize}
\item At tree level, the expressions produced by the package \code{AmplituhedronLG},\footnote{\url{https://github.com/GabrieleDian/AmplituhedronLG}} including products obtained with the general definition of the star product of~\cite{Dian:2021idl}.
\item At tree level and at one loop, the \textsc{Mathematica} package of~\cite{Bourjaily:2013mma}, which constructs the one-loop integrands from the BCFW recursion for loop integrands~\cite{Arkani-Hamed:2010zjl}. This includes sectors with four-mass boxes. The values agree in all the cases that we have tried, up to an overall sign of the one-loop integrands, which is a convention.
\item At one loop we have also verified that~\eqref{eq:oneloop} does not depend on $X$, that it satisfies~\eqref{eq:triple}, that it is invariant under cyclic rotations, that it reproduces the MHV integrand of~\cite{Arkani-Hamed:2010zjl}, and that $\cL_{n,n-4}/A_{n,n-4}$ is equal to $\cL_{n,0}$ at the parity conjugate twistors.
\item The correlator has been compared with the one-loop expression, with the explicit sum over labellings, and tested for permutation symmetry and conformal weight.
\end{itemize}
Finally, the most complete check is the duality between the correlator and the amplitudes, since the two sides are computed by independent parts of the code and the comparison is sensitive to all normalisations. At tree level we have verified~\eqref{eq:LL0} up to seventeen points, and at one loop~\eqref{eq:LL1} up to twelve points, where the sum over the nine sectors $\cL_{12,k}\star A_{12,8-k}$ is compared with the nine-loop correlator and its $10{,}525$ $f$-graphs. At the points used all the sectors and all the $f$-graphs give a nonzero contribution, so that a change of any single coefficient by one unit, or of the weight of a single sector, would spoil the equality.

The author directed and checked the work. The code was written almost entirely with the AI models Claude Opus 5.5 and 5.6 (Anthropic), and it was reviewed independently by OpenAI's Codex, which also contributed parts of the programs used in section~\ref{sec:extraction}. The evidence for its correctness comes from the checks described in this paper.

\begin{table}[t]
\centering
\small
\begin{tabular}{@{}lll@{}}
\toprule
quantity & compared with & range\\
\midrule
$A_{n,k}$ & \code{AmplituhedronLG} & $k=1$ and $k=n-4$, $n\le10$; $A_{7,2}$\\
$A_{n,k}$ & package of~\cite{Bourjaily:2013mma} & 26 cases with $n\le13$, $k\le5$\\
$A_{n,1}\star A_{n,1}$ & \code{AmplituhedronLG} & $n=6,7,8$\\
$\cL_{n,k}$ & package of~\cite{Bourjaily:2013mma} & 20 cases with $n\le12$, $k\le4$\\
$\cL_{n,0}$ & MHV integrand of~\cite{Arkani-Hamed:2010zjl} & $n=4,5,6,8$\\
$\cL_{n,k}$ & its parity conjugate & $k=n-4$, $n=5,\dots,8$\\
$\cG_N$ & explicit sums & $N\le7$\\
\eqref{eq:LL0} & tree level duality, $k=0,\dots,n-4$ & $n=6,\dots,17$\\
\eqref{eq:LL1} & one-loop duality, $k=0,\dots,n-4$ & $n=5,\dots,12$\\
\eqref{eq:fivepoint} & five-point correlator of~\cite{Bargheer:2026mhv}, $\ell\le3$ & $n=4+\ell$, $5+\ell$\\
\bottomrule
\end{tabular}
\caption{The main checks of the library.}
\label{tab:checks}
\end{table}

\subsection{Timings}

Table~\ref{tab:timings} gives the time needed to evaluate some amplitudes and products, including the construction of the diagrams by the recursion. For products the time is dominated by the sum over the pairs, and for the larger ones it amounts to about $0.2\,\mu{\rm s}$ per pair, because the elimination of the rows is shared between the diagrams. A reference implementation in Python of the same formulae is slower by a factor that grows from about $100$ to more than $1000$.

\begin{table}[t]
\centering
\small
\setlength{\tabcolsep}{4pt}
\begin{tabular}[t]{@{}lrr@{}}
\toprule
trees and products & pairs & time\\
\midrule
$A_{8,2}$ & 20 & 0.14 ms\\
$A_{10,3}$ & 175 & 0.67 ms\\
$A_{12,4}$ & $1{,}764$ & 6.3 ms\\
$A_{8,1}\star A_{8,2}$ & 200 & 0.19 ms\\
$A_{10,2}\star A_{10,3}$ & $18{,}375$ & 4.4 ms\\
$A_{12,3}\star A_{12,3}$ & $1{,}382{,}976$ & 0.24 s\\
$A_{13,3}\star A_{13,3}$ & $6{,}350{,}400$ & 1.1 s\\
$A_{14,3}\star A_{14,3}$ & $24{,}502{,}500$ & 4.1 s\\
\bottomrule
\end{tabular}\hspace{2.5em}
\begin{tabular}[t]{@{}lr@{}}
\toprule
one loop & time\\
\midrule
$\cL_{8,2}$ & 2.5 ms\\
$\cL_{10,3}$ & 20 ms\\
$\cL_{12,4}$ & 0.24 s\\
$\cL_{14,3}$ & 0.48 s\\
$\cL_{16,2}$ & 0.24 s\\
$\cL_{20,1}$ & 0.10 s\\
$\cL_{10,3}\star A_{10,3}$ & 0.17 s\\
$\cL_{12,4}\star A_{12,4}$ & 27 s\\
\bottomrule
\end{tabular}
\caption{Time per kinematic point on one core of an Intel Xeon Gold 6240 (2.60\,GHz), with $p=2^{61}-1$. For single amplitudes the second column gives the number of diagrams.}
\label{tab:timings}
\end{table}

For single amplitudes we can compare with the package of~\cite{Bourjaily:2013mma}. Note however that its purpose is different, since it produces analytic expressions, which it can then evaluate at rational points. For $\cL_{8,2}$ the generation of the expression takes $0.09$ seconds and its exact evaluation $0.4$ seconds, while for $\cL_{11,3}$ these numbers become $4.5$ and $32$ seconds. The evaluation in $\mathbb Z/p$ with \code{n4ne} takes $2.5$ and $49$ milliseconds. Part of the difference is due to the arithmetic with large rational numbers.

The time for the correlator at a generic point is given in table~\ref{tab:corrtime}, and at higher loops it is dominated by the sum over labellings. In the light-like limits fewer labellings contribute. For example, the limit of the nine-loop correlator on the twelve-gon with one free point takes about $20$ seconds for two points on $36$ cores, and the corresponding amplitudes $14$ seconds.

\begin{table}[t]
\centering
\small
\begin{tabular}{@{}lrrrrrrrr@{}}
\toprule
loops & 1 & 2 & 3 & 4 & 5 & 6 & 7 & 8\\
$N$ & 5 & 6 & 7 & 8 & 9 & 10 & 11 & 12\\
$f$-graphs & 1 & 1 & 1 & 3 & 7 & 26 & 127 & $1{,}060$\\
time & 7 ms & 13 ms & 22 ms & 42 ms & 0.12 s & 1.2 s & 28 s & 23 min\\
\bottomrule
\end{tabular}
\caption{Time to evaluate the correlator $\cG_N$ at a generic point, on one core of an AMD EPYC 9374F. Up to four loops it is dominated by the determinants and the projection.}
\label{tab:corrtime}
\end{table}

\section{Constraints on the correlator}\label{sec:constraints}

The right-hand side of~\eqref{eq:LL0} contains only tree amplitudes, and it can therefore be used to constrain the coefficients of the correlator at $\ell=n-4$ loops, without any input from lower loops.

\subsection{How many coefficients does the maximal limit fix?}\label{sec:rank}

Let $L_G=\lim\xi^{(n)}f_G$ be the maximal light-like limit of a single $f$-graph. Equation~\eqref{eq:LL0} is linear in the coefficients,
\begin{align}
\sum_Gc_G\,L_G(z)=\frac{1}{2A_{n,n-4}}\sum_kA_{n,k}A_{n,n-4-k}\ ,
\end{align}
and the number of independent combinations of the $c_G$ that it fixes is the number of linearly independent functions $L_G$. We take all the candidate $f$-graphs of the published data~\cite{Bourjaily:2016evz,Bourjaily:2025iad}, including those whose coefficient vanishes,\footnote{Some references count the plane embeddings, which are more than the graphs from eight loops on, e.g., $2{,}709$ and $43{,}017$ at eight and nine loops. See~\cite[Table~1]{He:2024cej}.} evaluate the $L_G$ modulo a prime at $40$ more points than there are graphs, and compute the rank of the resulting matrix. The results are given in table~\ref{tab:rank}.

\begin{table}[t]
\centering
\begin{tabular}{@{}rrrrrr@{}}
\toprule
loops & $n$ & $f$-graphs & nonzero coefficients & rank & free \\
\midrule
2 & 6 & 1 & 1 & 1 & 0\\
3 & 7 & 1 & 1 & 1 & 0\\
4 & 8 & 3 & 3 & 3 & 0\\
5 & 9 & 7 & 7 & 7 & 0\\
6 & 10 & 36 & 26 & 36 & 0\\
7 & 11 & 220 & 127 & 220 & 0\\
8 & 12 & 2{,}707 & 1{,}060 & 2{,}707 & 0\\
9 & 13 & 42{,}979 & 10{,}525 & 42{,}869 & 110\\
\bottomrule
\end{tabular}
\caption{The number of independent combinations of the coefficients of the $f$-graphs fixed by the maximal light-like limit (rank modulo a prime), and the number of those left free. Since the rank over the rationals can only be larger (see appendix~\ref{app:modp}), the last column is exact up to eight loops and an upper bound at nine.}
\label{tab:rank}
\end{table}

\paragraph{Up to eight loops} the rank is maximal. The square of the tree amplitude at $n=\ell+4$ points thus determines all the coefficients of the $\ell$-loop correlator. We have also solved the equations with the right-hand side computed from on-shell diagrams and found the known correlator, including the coefficients that vanish. This is consistent with~\cite{He:2024cej}, where the soft limit of the squared tree amplitude was found to be sufficient to fix all the coefficients up to $n=12$.

\paragraph{At nine loops} at least $42{,}869$ combinations are fixed, and at most $110$ are free. Four of the free ones correspond to four $f$-graphs without a Hamiltonian cycle, whose limit vanishes identically, and all four have coefficient zero. For the other $106$ we have reconstructed linear relations with rational coefficients among the limits of $f$-graphs with Hamiltonian cycles, and verified them at new points and at a third prime. In the basis that we use they involve between $240$ and $3{,}636$ graphs each. These relations are due to the four-dimensional kinematics. Indeed, different $f$-graphs never produce the same monomial in the $x^2_{ab}$, so the $L_G$ would be independent if the $x^2_{ab}$ were, and we find no relation for light-like polygons in $D=5,\dots,12$ dimensions.

In fact, by evaluating the $f$-graphs at generic four-dimensional points we find $106$ such relations already before the limit, and there cannot be more (see appendix~\ref{app:gram}). Gram identities of this kind are known for non-planar graphs at three loops~\cite{Eden:2012tu}. The planar $f$-graphs were shown to be independent in four dimensions up to seven loops in~\cite{Caron-Huot:2021usw}. At eight loops their independence was suggested by the observations of~\cite{Bourjaily:2015bpz} on their collinear limits, and it follows from the rank in table~\ref{tab:rank}. The first planar relations thus appear only at nine loops.

As a function in four dimensions the nine-loop correlator is thus fixed by the maximal light-like limit up to a combination of the four graphs without a Hamiltonian cycle. The individual coefficients, however, are ambiguous in four dimensions, and the light-like limit fixes the $12{,}061$ of them that do not appear in any of the $110$ free combinations.

At ten loops there are about $9\cdot10^5$ $f$-graphs, and the dense linear algebra that we used is no longer feasible.

\subsection{Twelve and thirteen loops}\label{sec:n1617}

At higher loops~\eqref{eq:LL0} provides a test of the correlator which is independent of the graphical rules used to compute it. We have evaluated both sides for all $n\le17$, i.e., up to thirteen loops (see table~\ref{tab:checks}), with dedicated versions of the programs for the last two cases (see appendix~\ref{app:labellings}).

\paragraph{Sixteen points.} At twelve loops the correlator was computed in~\cite{Bourjaily:2025iad}. It has $35{,}503{,}735$ nonzero coefficients, and their $f$-graphs have $1.76\cdot10^{11}$ Hamiltonian cycles. The recomputation in~\cite{Dian:thirteen} found a different value for one coefficient, $25/8$ instead of $57/8$, for one of the two $f$-graphs that have no double triangle and are therefore not seen by the cusp rule~\cite{He:2024cej}.\footnote{It is the graph in the seventh row of the file distributed with~\cite{Bourjaily:2025iad}. It has no numerator and $368$ Hamiltonian cycles.} The square of the sixteen-point tree amplitude, a sum over $8.5\cdot10^{10}$ pairs of on-shell diagrams with $k\le n-4-k$, distinguishes the two values. At two random points and for each of two primes it agrees with the correlator with $25/8$, and disagrees with the one with $57/8$.

\paragraph{Seventeen points.} At thirteen loops the correlator of~\cite{Dian:thirteen} has $696{,}805{,}459$ nonzero coefficients. Their maximal limit requires $2.0\cdot10^{11}$ Hamiltonian cycles, since $f$-graphs with the same denominator share them, and $2.2\cdot10^{14}$ terms. The amplitude side is a sum over $7.5\cdot10^{11}$ pairs of on-shell diagrams. The two sides agree at two random points, for each of two primes.

To see how sensitive this test is, we have computed the contribution of every $f$-graph separately. Each $f$-graph with nonzero coefficient has at least $350$ Hamiltonian cycles, and all the contributions are different from zero in all four evaluations, except for one that vanishes in one of them. Hence a change of any single coefficient by one unit would be detected. An $f$-graph missing from the result would also be detected, unless its limit vanishes identically or, accidentally, at our points. The former happens for graphs without a Hamiltonian cycle. However, by exhaustive enumeration with \code{plantri}~\cite{Brinkmann2007FastGO} we have verified that every three-connected planar graph with minimum degree at least four has a Hamiltonian cycle for $n\le18$, in agreement with~\cite{Goedgebeur:2024polyhedra}, where this is shown for $n\le22$. The graphs that this test cannot see are therefore among those of connectivity one and two, or have a limit that vanishes by cancellation.

On the other hand, the test does not see changes of the coefficients that leave the maximal limit invariant. An example comes from the two families of $f$-graphs found in~\cite{Dian:thirteen}, with $1{,}238{,}161$ and $64$ members, each with one parameter that is not fixed by the thirteen-loop cusp and triangle rules. In the normalisation of~\cite{Dian:thirteen}, the changes of the maximal limit under a shift of each parameter are nonzero, and they are opposite to each other in all four evaluations. With the other coefficients held fixed, the seventeen-point amplitude thus determines the difference of the two parameters and leaves their common shift free, although we do not have a proof that the latter drops out identically.

\subsection{The five-point correlator}\label{sec:fivepoint}

The integrand $F_5^{(\ell)}$ of the correlator of five stress-tensor multiplets has recently been computed up to $\ell=3$ in~\cite{Bargheer:2026mhv}, by a bootstrap based on superconformal symmetry, permutation symmetry and the operator product expansion. It is a component of the $(5{+}\ell)$-point Born-level correlator in analytic superspace, where each point has four Grassmann variables $\rho_{i,\alpha b}$ with $\alpha,b=1,2$. The five operators have $\rho_i=0$, and $F_5^{(\ell)}$ is the coefficient of $\prod_i\rho_i^4$ over the $\ell$ integration points, with $\rho_i^4=\rho_{i,11}\rho_{i,12}\rho_{i,21}\rho_{i,22}$. Consider a light-like $n$-gon whose vertices are the five operators and $m=n-5$ of the integration points, while the other $\ell-m$ are generic. The duality gives~\cite{Eden:2011yp,Eden:2011ku,Bargheer:2026mhv}
\begin{align}
\lim_{x^2_{i\,i+1}\to0}\ \prod_{i=1}^nx^2_{i\,i+1}\ F_5^{(\ell)}=\prod_{i=1}^ny^2_{i\,i+1}\ \Big[\sum_{k=0}^{m}\ \sum_{\ell_L\cup\ell_R}\cL_{n,k}(\ell_L)\,\cL_{n,m-k}(\ell_R)\Big]_{\prod\rho^4}\ , \label{eq:fivepoint}
\end{align}
where $y_{ij}^2$ are the distances in the internal space, the product of the $\rho^4$ is over the $m$ integration points on the polygon, and the second sum is over the distributions of the other $\ell-m$, as in~\eqref{eq:duality}. The limit was verified in~\cite{Bargheer:2026mhv} for all $5\le n\le5+\ell$ and $\ell\le3$. Here we repeat the check with the localised on-shell diagrams, for the cases in which the amplitudes are needed at most at one loop, $\ell-m\le1$.

Note that here the degree in the Grassmann variables is $4(n-5)$, one step below the maximal one, so that the dependence on them is not a common factor as in~\eqref{eq:top}. The component that appears in~\eqref{eq:fivepoint} can be computed as in section~\ref{sec:amplitudes}, with a different substitution for $\chi$. The point $x_i$ of the polygon is the line $(i{-}1\,i)$, with $z_{i-1}$ and $z_i$ as its basis, to which we attach two covectors $y_{i,bA}$, $b=1,2$, that define a point of the internal space. The distance $y_{ij}^2$ is the determinant of the $4\times4$ matrix with rows $y_{i,1},y_{i,2},y_{j,1},y_{j,2}$. The twistor $z_i$ lies on the lines $x_i$ and $x_{i+1}$, and the dictionary of~\cite{Eden:2011ku} reads
\begin{align}
\sum_A\chi_i^A\,y_{i,bA}=\rho_{i,2b}\ ,\qquad \sum_A\chi_i^A\,y_{i+1,bA}=\rho_{i+1,1b}\ . \label{eq:rhochi}
\end{align}
The solution of these equations is of the form $\chi_i^A=\sum_rV_{iA,r}\,\rho_r$, where $r$ runs over the $4m$ variables that are different from zero. The substitution~\eqref{eq:chi} is of the same form, with the variables $\eta_a^B$ in place of $\rho_r$ and $V_{iA,aB}=w_{ai}\,\delta_{AB}$. As in that case, the component of the product of two diagrams is a single determinant,
\begin{align}
\big[\delta^{4k}(C_\sigma\chi)\ \delta^{4(m-k)}(C_\tau\chi)\big]_{\prod\rho^4}=\det\!\left[\left(\begin{pmatrix}C_\sigma\\C_\tau\end{pmatrix}\otimes\mathbf 1_4\right)V\right]\ , \label{eq:det4m}
\end{align}
now of size $4m$, and there is no need to expand in Grassmann variables. The function \code{five\_point\_limit} of the module \code{n4ne.fivepoint} computes the right-hand side of~\eqref{eq:fivepoint} in this way, with one or no loop points.

For the left-hand side we take the expressions published with~\cite{Bargheer:2026mhv}. They are sums over permutations of superconformal invariants, which we evaluate from their definition, again as determinants. We use the published normalisations without adjustment. At one loop the pentagon was used to fix the normalisation of the published expression, so that in this case only the dependence on the kinematics is tested. We have considered all the inequivalent positions of the integration points on the polygon, see table~\ref{tab:fivepoint}. The two sides agree at a random point for each of four primes. The agreement is lost if one coefficient of the correlator, the middle one in each file, is changed by one unit, and for $m\ge2$ also if the products of two non-MHV amplitudes are left out. For $n=7$, $\ell=3$ the limit contains the one-loop N$^2$MHV integrand $\cL_{7,2}$, which in~\cite{Bargheer:2026mhv} was obtained by solving the conditions from its double cuts, and is given here directly by~\eqref{eq:oneloop}.

\begin{table}[t]
\centering
\begin{tabular}{@{}rrrlrr@{}}
\toprule
$\ell$ & $n$ & $m$ & amplitudes & positions & pairs\\
\midrule
1 & 5 & 0 & $2\cL_{5,0}$ & 1 & 5\\
1 & 6 & 1 & $2A_{6,1}$ & 1 & 6\\
2 & 6 & 1 & $2\cL_{6,1}+2\cL_{6,0}A_{6,1}$ & 1 & 51\\
2 & 7 & 2 & $2A_{7,2}+A_{7,1}^2$ & 3 & 48\\
3 & 7 & 2 & $2\cL_{7,2}+2\cL_{7,1}A_{7,1}+2\cL_{7,0}A_{7,2}$ & 3 & 574\\
3 & 8 & 3 & $2A_{8,3}+2A_{8,2}A_{8,1}$ & 5 & 420\\
\bottomrule
\end{tabular}
\caption{The limits~\eqref{eq:fivepoint} of the five-point correlator at $\ell$ loops on an $n$-gon that we have verified. The last two columns give the number of positions of the $m$ integration points on the polygon, up to rotations and reflections, and the number of pairs of terms. In the rows with one-loop integrands these are the pairs with the loop in the first factor, whose sum is multiplied by two.}
\label{tab:fivepoint}
\end{table}

\section{Individual amplitudes from the correlator}\label{sec:extraction}

The light-like limit of the correlator gives a sum of products of amplitudes. Heslop and Tran asked whether the individual amplitudes can be recovered from this combination~\cite{Heslop:2018zut}, extending earlier observations at five and six points~\cite{Eden:2011ku,Ambrosio:2013pba}. They extracted the six- and seven-point trees within a basis of Yangian invariants. At seven points the correlator leaves an inverse rescaling of the two intermediate sectors, which parity reduces to a sign, while at one loop they found that the amplitudes of two complementary sectors can be shifted by opposite multiples of their trees. With an ansatz for the two-loop integrands, together with parity and cyclicity, they fixed this freedom up to the exchange of MHV and $\overline{\text{MHV}}$, and they obtained the parity-even part of the two-loop amplitudes. This led them to suggest that the correlator contains the information on all the amplitudes.

In this section we extend the analysis of the trees and of the one-loop integrands to eight, nine and ten points. For the last step we use cuts on which the two-loop amplitudes drop out, so that no ansatz for them is needed. Our assumptions are the following.
\begin{itemize}
\item We take as input the correlator, $A_{n,0}=1$ and the normalised $\overline{\text{MHV}}$ tree $A_{n,n-4}$, which is a single $\delta$-function. The trees require the correlator at $n-4$ loops, the one-loop integrands at $n-3$ loops, and the freedom that they leave is fixed with the correlator at $n-2$ loops.
\item The other trees are linear combinations, with constant coefficients, of the rational Yangian invariants of appendix~\ref{app:invariants}. At nine and ten points we take them to be cyclic, but we do not impose parity.
\item The one-loop integrands are linear combinations of these invariants, and of those associated with the four-mass boxes, multiplied by dual conformal boxes and pentagons, as in~\eqref{eq:ansatz}. We impose neither cyclicity nor parity on their coefficients.
\end{itemize}
All the results of this section are obtained numerically over prime fields, and the BCFW amplitudes are used only to check the solutions, except at nine points without cyclicity.

\subsection{Tree level}\label{sec:trees}

Let $r=n-4$ and write $A_k$ for $A_{n,k}$. The tree-level equation~\eqref{eq:LL0} reads
\begin{align}
\sum_{k=1}^{r-1}A_kA_{r-k}=2A_r\big(H_n^{(0)}-1\big)\ . \label{eq:quad}
\end{align}
We look for its solutions of the form $A_k=\sum_ia^{(k)}_iY^{(k)}_i$ with constant coefficients, where $Y_i^{(k)}$ is a basis of rational Yangian invariants. By this we mean the space spanned by the residues of the Grassmannian integral~\cite{Arkani-Hamed:2012zlh} on all positroid cells of dimension $4k$ with kinematic support. For cells with two solutions we include the sum over the two. The dimensions of these spaces are given in appendix~\ref{app:invariants}, and at eight points they agree with the recent classification of~\cite{Cao:2026gnc}.

The key point is that equation~\eqref{eq:quad} is quadratic in the coefficients, but linear in their products. We therefore solve first
\begin{align}
\sum_{k=1}^{r-1}\sum_{i,j}M^{(k)}_{ij}\ Y_i^{(k)}\star Y_j^{(r-k)}=2A_r\big(H_n^{(0)}-1\big)\ ,\qquad M^{(r-k)}=\big(M^{(k)}\big)\tr\ , \label{eq:linear}
\end{align}
for the matrices $M^{(k)}$, with the products evaluated from~\eqref{eq:product}, and then impose $M^{(k)}_{ij}=a_i^{(k)}a_j^{(r-k)}$. If the products of invariants are linearly independent the matrices are unique. A nonzero matrix of rank one determines its two factors up to $A_k\to\lambda A_k$, $A_{r-k}\to\lambda^{-1}A_{r-k}$, and for $k=r/2$ up to a sign. This freedom is already present in~\eqref{eq:quad}, and parity, which relates $A_k$ to $A_{r-k}$, would reduce $\lambda$ to a sign. Note that this argument covers all solutions, and not only those in the neighbourhood of the known one.

\begin{table}[t]
\centering
\small
\setlength{\tabcolsep}{4pt}
\begin{tabular}{@{}rlrrll@{}}
\toprule
$n$ & invariants & unknowns & independent products & solution & primes\\
\midrule
6 & all & $5$ & 9 of 15 & unique up to sign & 12\\
7 & all & $15+15$ & 169 of 225 & unique up to $\lambda$ & 12\\
8 & all & $35+103+35$ & $4{,}645$ of $6{,}581$ & unique up to $\lambda$, sign & 12\\
8 & cyclic & $5+14+5$ & 130 of 130 & unique up to $\lambda$, sign & 2\\
9 & cyclic & $8+54+54+8$ & $2{,}980$ of $2{,}980$ & unique up to $\lambda,\lambda'$ & 12\\
10 & cyclic & $14+170+382+170+14$ & $102{,}245$ of $102{,}249$ & unique up to $\lambda,\lambda'$, sign & 2\\
\bottomrule
\end{tabular}
\caption{Tree-level amplitudes from the correlator. The unknowns are the coefficients of the Yangian invariants for $k=1,\dots,n-5$. The fourth column gives the number of independent products of two invariants out of the total number.}
\label{tab:extraction}
\end{table}

The results are given in table~\ref{tab:extraction}, and at six and seven points we recover those of~\cite{Heslop:2018zut}. In the cyclic case at eight and nine points all the products are linearly independent, and the matrices that solve~\eqref{eq:linear} have rank one. The other cases need the rank-one conditions in an essential way, and we discuss them in turn.

\paragraph{Eight points without cyclicity.} Of the $6{,}581$ products $1{,}683$ vanish, and the remaining $4{,}898$ satisfy $253$ linear relations. The linear equations~\eqref{eq:linear} fix $2{,}111$ of the products $a_ia_j$ individually. If a product is fixed to zero and one factor is different from zero, the other factor vanishes, while a product that is fixed to a nonzero value expresses one factor in terms of the other. Inserting these conditions fixes more products, and by repeating this procedure we find that $50$ of the $70$ coefficients of $A_1$ and $A_3$ vanish, while the other $20$ are different from zero and are determined once one of them is normalised with $\lambda$. For $A_2$ the same steps leave one coefficient for which we have to distinguish whether it vanishes or not. If it vanishes the equations have no solution, while if it does not the remaining polynomial equations, of degree two and three, determine all the $103$ coefficients up to the overall sign. Remarkably, the solution is cyclic, although this was not assumed.

\paragraph{Ten points.} Four linear relations appear among the $102{,}249$ products. They are all of the form $u\star w_i=0$, with the same cyclic invariant $u$ and four independent invariants $w_i$ in the $k=3$ sector (see appendix~\ref{app:invariants}). The general solution for the matrix of the middle sector is then
\begin{align}
M^{(3)}=a\,a\tr+u\,w\tr+w\,u\tr=B\begin{pmatrix}1&0&0\\0&0&1\\0&1&0\end{pmatrix}B\tr\ ,\qquad B=(a\ \,u\ \,w)\ ,
\end{align}
where $a$ is the vector of the coefficients of the known solution, and $w$ is any combination of the $w_i$. Since the vectors $a,u,w_1,\dots,w_4$ are linearly independent, for $w\neq0$ the matrix $B$ has rank three, and so has $M^{(3)}$, because the matrix in the middle is invertible. The condition that $M^{(3)}$ has rank one thus implies $w=0$, and the solution is unique. It would be interesting to understand why the invariant $u$ has this property.

\paragraph{Nine points without cyclicity.} In this case we have a weaker result, which is obtained by expanding~\eqref{eq:quad} around the BCFW amplitudes. The derivative of the equation has rank $1{,}082$ on $1{,}084$ unknowns, as expected from the two rescalings. No other solution exists in the neighbourhood of the known one, but we cannot exclude isolated solutions that are not cyclic.

In all cases the solution agrees with the BCFW amplitudes up to the freedom described above. As a test of the procedure we have changed the nonzero coefficients of the correlator at eight, nine and ten points, one at a time, by one unit. In every case the right-hand side of~\eqref{eq:linear} left the space spanned by the products.\footnote{At ten points this was done for the $26$ nonzero coefficients of $\cF^{(6)}$, in the smaller space of invariants that are symmetric also under reflections.}

\subsection{One loop}\label{sec:oneloopextraction}

At one loop the unknown integrands enter~\eqref{eq:LL1} linearly, while the trees are known from the previous step. For a box $b=(a_1,a_2,a_3,a_4)$ let $D_b=\br{\ell\,a_1}\br{\ell\,a_2}\br{\ell\,a_3}\br{\ell\,a_4}$ and
\begin{align}
u=x_{a_1a_3}^2x_{a_2a_4}^2\ ,\quad v=x_{a_1a_2}^2x_{a_3a_4}^2\ ,\quad w=x_{a_1a_4}^2x_{a_2a_3}^2\ ,\qquad \Delta_b=(u-v-w)^2-4vw\ .
\end{align}
The dual conformal boxes are $u/D_b$, $v/D_b$ and $w/D_b$, when their numerators do not vanish. As in~\cite{Heslop:2018zut} we multiply them by the rational Yangian invariants, and we add the parity-odd pentagons $P_t$ defined in section~\ref{sec:oneloop}. From eight points on this is not sufficient, because of the four-mass boxes. The leading singularities of such a box on its two solutions, $Y_{b,\pm}$, contain $\sqrt{\Delta_b}$. The combination $\sqrt{\Delta_b}\,(Y_{b,+}-Y_{b,-})$ is rational, but it is not of the form of a rational invariant times $u$, $v$ or $w$. Our ansatz is therefore
\begin{align}
\cL_k={}&\sum_b\frac{1}{D_b}\bigg[\sum_{\nu\in\{u,v,w\}}\!\!\nu\,\sum_ic^{(k)}_{b\nu i}\,Y^{(k)}_i+\sqrt{\Delta_b}\,\sum_\alpha h^{(k)}_{b\alpha}\big(Y^{(k)}_{b\alpha,+}-Y^{(k)}_{b\alpha,-}\big)\bigg]\nonumber\\
&+\sum_tP_t\sum_ig^{(k)}_{ti}\,Y^{(k)}_i\ , \label{eq:ansatz}
\end{align}
where the second term is present only for the four-mass boxes, and the index $\alpha$ runs over the different invariants of the four corners. For the two four-mass boxes at eight points there is one, with $k=2$. For the nine at nine points there is one for each of $k=2,3$. At ten points there are ten boxes with corners of $2,2,2,4$ particles, for which there are $1,5,1$ invariants for $k=2,3,4$, and fifteen with corners of $2,2,3,3$ or $2,3,2,3$ particles, for which there are $1,2,1$. In the first case the five invariants with $k=3$ are the $R$-invariants of the six-point corner.

At fixed external twistors the functions $1/D_b$ and $P_t$ of the loop line are linearly independent (see section~\ref{sec:oneloop}), and the problem splits into one linear system for each box and each pentagon. The system of a box determines the coefficients of all its numerators together, from several external points. All the systems have a solution (see table~\ref{tab:oneloop}), and the only freedom is
\begin{align}
\cL_k\to\cL_k+A_k\,J_k\ ,\qquad \cL_{r-k}\to\cL_{r-k}-A_{r-k}\,J_k\ ,\qquad 0\le k<r/2\ , \label{eq:J}
\end{align}
with $J_k$ any combination with constant coefficients of the boxes $u/D_b$, $v/D_b$, $w/D_b$ and of the pentagons. In particular the middle sector $k=r/2$ is completely determined, including its parity-odd part, and so are the coefficients $h$ of the four-mass boxes. On the other hand, if we leave out the latter in any of the sectors, the systems of the four-mass boxes have no solution. At ten points the solution reproduces the NMHV trees at the corners with five and six legs.

\begin{table}[t]
\centering
\begin{tabular}{@{}rrrrrl@{}}
\toprule
$n$ & boxes, pentagons & integrands & invariants & free & primes\\
\midrule
6 & 15, 5 & $18+5$ & 7 & $23$ & 12\\
7 & 35, 15 & $49+15$ & 32 & $2\times64$ & 12\\
8 & 70, 35 & $110+35$ & 175 & $2\times145$ & 12\\
9 & 126, 70 & $216+70$ & $1{,}086$ & $3\times286$ & 12\\
10 & 210, 126 & $385+126$ & $7{,}383$ & $3\times511$ & 4\\
\bottomrule
\end{tabular}
\caption{One-loop integrands from the correlator. The third column gives the number of boxes with their numerators and of parity-odd pentagons, the fourth the number of rational invariants for $k=0,\dots,r$ that can multiply each of them. The free coefficients are exactly those of the transformation~\eqref{eq:J}. At ten points we solved the systems of the boxes with more than one numerator for one box in each class under rotations. The others follow from the cyclicity of the trees.}
\label{tab:oneloop}
\end{table}

We have also checked the solution without using the correlator. At eight, nine and ten points $\cL_k$ is equal to the product of four tree amplitudes, up to~\eqref{eq:J}, on both solutions of the quadruple cuts of all the types of boxes.

\subsection{The remaining freedom}\label{sec:freedom}

As observed in~\cite{Heslop:2018zut}, the freedom~\eqref{eq:J} can be fixed at the next order. We denote the two-loop integrands by $\cM_k(\ell_1,\ell_2)$. The two-loop part of~\eqref{eq:duality} is
\begin{align}
A_r\,H_n^{(2)}=\sum_{k=0}^r\cM_k(\ell_1,\ell_2)\,A_{r-k}+\sum_{k=0}^r\cL_k(\ell_1)\,\cL_{r-k}(\ell_2)\ . \label{eq:LL2}
\end{align}

\paragraph{Crossing cuts.} To eliminate the first term we cut the four propagators of a box $b_1$ in $\ell_1$ and those of a box $b_2$ in $\ell_2$. In a planar two-loop graph the four propagators that connect $\ell_1$ to the external polygon divide it into four regions, and $\ell_2$ must be in one of them. The two boxes can thus appear together only if the four points of one lie between two consecutive points of the other, in the cyclic order and including the end points. In all the other cases, in which we say that the boxes cross, no planar two-loop integrand has all the eight poles, and
\begin{align}
A_r\,{\rm Res}_{b_1,b_2}H_n^{(2)}=\sum_{k=0}^r\cL_k(\ell_1)\big|_{b_1}\ \cL_{r-k}(\ell_2)\big|_{b_2}\ , \label{eq:crossing}
\end{align}
where the vertical bar denotes the residue on the cut.

On some of the solutions of the eight cut conditions, however, also the propagator $x_{\ell_1\ell_2}^2$ between the two loop points vanishes, and a term with this pole and only seven of the external ones could contribute. This is avoided by taking the residues in a suitable order. We choose one of the eight propagators such that (i) $x^2_{\ell_1\ell_2}$ is not zero on the solution of the other seven cut conditions, and (ii) the other seven points still cannot be drawn without crossing, and we take the residue in this propagator last. By (i) the pole in $x^2_{\ell_1\ell_2}$ plays no role in the first seven residues, and by (ii) no planar term has these seven poles together with it. The same is true for the terms of $H^{(2)}_n$, since $f$-graphs are planar. Equation~\eqref{eq:crossing} then holds with the residue of $H_n^{(2)}$ given by the coefficient of the eight external poles. When the two boxes are the same we leave out the solutions with $\ell_1=\ell_2$. We have verified case by case that such a propagator exists for all the cuts that we use. For example, at ten points $x^2_{\ell_1\ell_2}$ vanishes on $1{,}576$ of the $18{,}684$ cuts.

\paragraph{Solving for $J_k$.} We start from one solution $\cL_k$ of the one-loop equations and insert~\eqref{eq:J} in~\eqref{eq:crossing}. For $0<k<r/2$ the two terms $k$ and $r-k$ change by
\begin{align}
J_k(\ell_1)\,a_k(\ell_2)+J_k(\ell_2)\,a_k(\ell_1)-2A_kA_{r-k}\,J_k(\ell_1)J_k(\ell_2)\ ,\qquad a_k=A_k\cL_{r-k}-A_{r-k}\cL_k\ . \label{eq:Jquad}
\end{align}
For $k=0$ the combination $c=\cL_0+\cL_r/A_r$ is already fixed at one loop. We write $\cL_0=\frac c2+O$ and $\cL_r=A_r\big(\frac c2-O\big)$, and the two terms give
\begin{align}
A_r\Big(\frac{c(\ell_1)\,c(\ell_2)}2-2\,O(\ell_1)\,O(\ell_2)\Big)\ .
\end{align}
On the cut of a given box each $J_k$, and $O$, reduces to a few numbers, namely the coefficients of the numerators of the box and one coefficient for the pentagons. All the pentagons that contain the box have in fact the same value on the cut up to a sign. We treat the coefficients at $b_1$, those at $b_2$ and their products as independent unknowns, so that for every pair of boxes we have again a linear system. The coefficients of the $J_k$ with $0<k<r/2$ enter linearly in~\eqref{eq:Jquad}, and they are all determined. For $O$ we only obtain products, but from three of them that are different from zero we find
\begin{align}
O_i^2=\frac{(O_iO_j)\,(O_iO_k)}{O_jO_k}\ .
\end{align}
This fixes $O_i$ up to a sign, and the other products fix the relative signs. The coefficients of the pentagons follow from those at the boxes by linear algebra. Finally we insert the solution in all the original equations.

We have used all pairs of crossing boxes up to nine points, and $4{,}684$ of the $20{,}505$ pairs at ten points (see table~\ref{tab:twoloop}). These are the pairs in which at least one of the boxes belongs to a set of $26$, which consists of one representative for each of the $22$ classes under rotations and of the four boxes $(3,4,j,j{+}1)$ with $j=5,\dots,8$, without which some of the coefficients of $O$ would not appear in any nonzero product. All the $J_k$ are fixed, and $O$ is fixed up to its sign. It turns out to be a combination of pentagons only, i.e., it is odd under parity. The sign exchanges $\cL_0\leftrightarrow\cL_r/A_r$, and it cannot be determined from the correlator, which is symmetric under this exchange. With one choice of the sign all the integrands agree with the products of four trees on the quadruple cuts. We thus conclude that, within our ansatz, the correlator determines the one-loop integrands of all the N$^k$MHV amplitudes up to ten points, up to the exchange of MHV and $\overline{\text{MHV}}$ and to the normalisation of the trees. The parity-odd part of the MHV integrand obtained in this way is that of the known chiral representation~\cite{Arkani-Hamed:2010pyv}.

\begin{table}[t]
\centering
\begin{tabular}{@{}rrrlll@{}}
\toprule
$n$ & $f$-graphs & crossing pairs & unknown functions & result & primes\\
\midrule
6 & 3 & 117 & $O$ & fixed up to a sign & 12\\
7 & 7 & 602 & $O,J_1$ & fixed up to the sign of $O$ & 12\\
8 & 26 & $2{,}341$ & $O,J_1$ & fixed up to the sign of $O$ & 12\\
9 & 127 & $7{,}461$ & $O,J_1,J_2$ & fixed up to the sign of $O$ & 12\\
10 & $1{,}060$ & $4{,}684$ & $O,J_1,J_2$ & fixed up to the sign of $O$ & 4\\
\bottomrule
\end{tabular}
\caption{The equations on crossing pairs of boxes, which fix the freedom~\eqref{eq:J}. The second column gives the number of $f$-graphs with nonzero coefficients in $\cF^{(n-2)}$.}
\label{tab:twoloop}
\end{table}

\subsection{Two-loop leading singularities}\label{sec:twoloops}

Finally, let us consider the other cuts, on which equation~\eqref{eq:LL2} constrains the two-loop integrands. When eight propagators are cut the first sum becomes a combination of products of Yangian invariants, and we obtain a linear system for the two-loop leading singularities on that cut. There are two types of planar cuts: either $\ell_1$ and $\ell_2$ are on two boxes that do not cross, or $\ell_1$ is on a box, and $\ell_2$ on three external propagators and on $x^2_{\ell_1\ell_2}=0$. Counting all the solutions of the cut conditions there are $12+168$ of them at six points, $112+784$ at seven points and $576+2{,}688$ at eight points. We have solved all these systems, for twelve primes, and all of them have a solution, unique up to the analogue of~\eqref{eq:J} and, at eight points, to the relations that express $Y_++Y_-$ in terms of rational invariants. In our basis the coefficients are $0$ and $\pm1$, and at seven points also $2$.

Note that for $k=0$ and $k=r$ this determines only the combination $\cM_0A_r+\cM_r$. A complete two-loop integrand also requires the composite cuts, on which fewer external propagators are cut~\cite{Bourjaily:2015jna}, and we leave this for the future.

\section{Positivity, convexity and minima}\label{sec:positivity}

In this section we explore the amplitudes as functions on the amplituhedron. Most of the statements are evidence and not proofs. At fixed positive $Z$, i.e., with positive ordered maximal minors, we denote by $\Omega(Y)$ the function $A_{n,K}$ or a product $A_{n,k_1}\star A_{n,K-k_1}$.

\paragraph{Derivatives.} The function \code{gradient(Z, Y, k1)} returns the value of $A_{n,k_1}\star A_{n,K-k_1}$ at a real point, for $K\le8$, together with its derivatives with respect to all the components of $Z$ and $Y$. They are obtained by backpropagation: the operations of the recursion are recorded, and then run through once in the opposite order. At random points this typically takes $8$ to $10$ times as long as one value modulo a prime, e.g., $0.7$~ms for the $60$ derivatives of $A_{8,2}$ and $4$~ms for the $91$ derivatives of $A_{10,3}$, on one core of an AMD EPYC 7543. The calculation is in extended precision, and digits are lost close to the poles, physical or spurious. For this reason the function also returns an estimate of the relative error, which is not a bound and includes a test of the covariance of the result under a change of basis of the $(K{+}4)$-dimensional space. If it is too large the recursion is started from another leg, since this changes the spurious poles but not the amplitude, and if no leg is good enough the function stops with an error. We have compared the results with derivatives computed in rational arithmetic at about $2{,}500$ points, many of them close to a pole. The relative error of the largest derivatives was never above $2\cdot10^{-6}$, and it was at most $80$ times the estimate.

\paragraph{Positivity.} The amplitudes are expected to be positive inside the amplituhedron, and this has been verified numerically in many cases~\cite{Arkani-Hamed:2014dca}. For $K=n-4$ one can ask the same question for the products, and for the amplituhedron-like geometries of~\cite{Dian:2021idl}, which are defined by the signs of the physical brackets $\br{Y\,i\,i{+}1\,j\,j{+}1}$ and by a flipping number $f=0,\dots,K$, where the amplituhedron has $f=K$. We have generated random rational points in the geometries with all values of $f$, with a loop line of flipping number $f+2$, and evaluated all the products $A_{n,k_1}\star A_{n,K-k_1}$ and $\cL_{n,k_1}\star A_{n,K-k_1}$. At $1402$, $180$, $205$ and $37$ points for $n=6,7,8,9$ they are all positive, also when $k_1$ is not related to $f$. Two further points were discarded because a denominator vanishes, and three at $n=9$ because their evaluation was not completed. For comparison, at $285$ generic points with $n=7$ the two signs are about equally frequent.

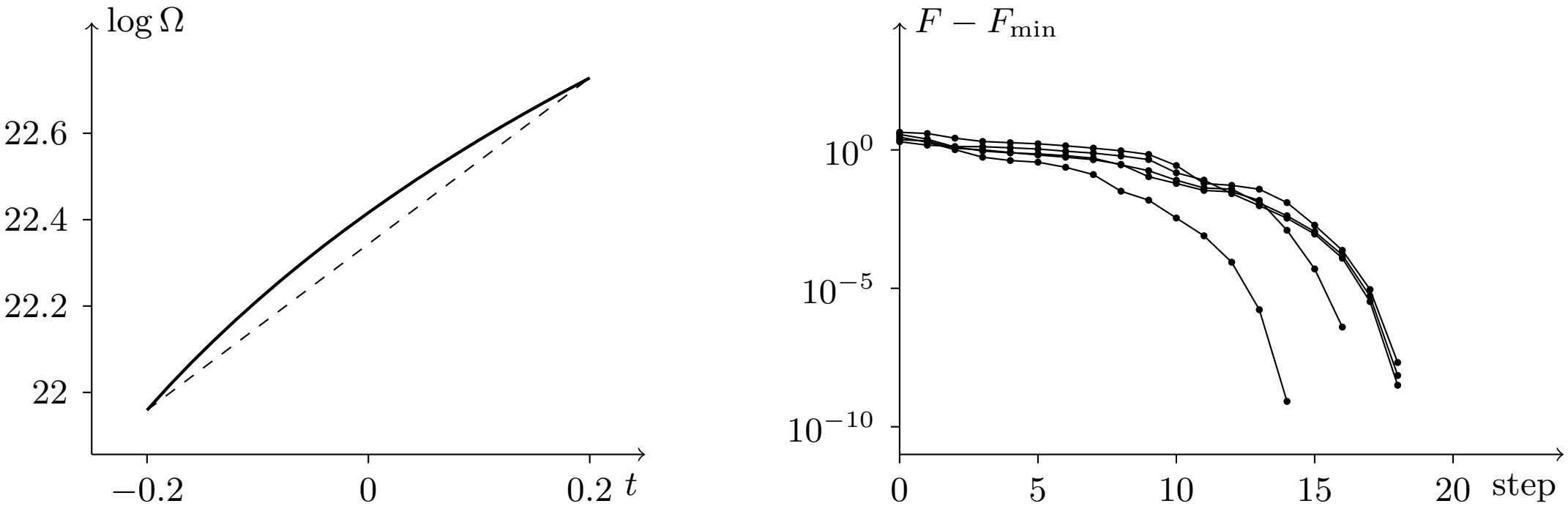
\begin{figure}[t]
\centering
\begin{tikzpicture}[font=\footnotesize]
\draw[->] (0,0) -- (5,0) node[below left=1pt and -2pt] {$t$};
\draw[->] (0,0) -- (0,3.9) node[right] {$\log\Omega$};
\draw (0.50,0) -- ++(0,-0.08) node[below] {$-0.2$};
\draw (2.50,0) -- ++(0,-0.08) node[below] {$0$};
\draw (4.50,0) -- ++(0,-0.08) node[below] {$0.2$};
\draw (0,0.560) -- ++(-0.08,0) node[left] {$22$};
\draw (0,1.340) -- ++(-0.08,0) node[left] {$22.2$};
\draw (0,2.120) -- ++(-0.08,0) node[left] {$22.4$};
\draw (0,2.900) -- ++(-0.08,0) node[left] {$22.6$};
\draw[dashed] (0.500,0.400) -- (4.500,3.400);
\draw[thick] plot coordinates {(0.500,0.400) (0.700,0.620) (0.900,0.828) (1.100,1.025) (1.300,1.213) (1.500,1.392) (1.700,1.564) (1.900,1.728) (2.100,1.886) (2.300,2.037) (2.500,2.183) (2.700,2.323) (2.900,2.459) (3.100,2.590) (3.300,2.716) (3.500,2.839) (3.700,2.958) (3.900,3.073) (4.100,3.185) (4.300,3.294) (4.500,3.400)};
\begin{scope}[xshift=7.3cm]
\draw[->] (0,0) -- (6,0) node[below left=1pt and -2pt] {step};
\draw[->] (0,0) -- (0,3.9) node[right] {$F-F_{\rm min}$};
\draw (0.00,0) -- ++(0,-0.08) node[below] {$0$};
\draw (1.25,0) -- ++(0,-0.08) node[below] {$5$};
\draw (2.50,0) -- ++(0,-0.08) node[below] {$10$};
\draw (3.75,0) -- ++(0,-0.08) node[below] {$15$};
\draw (5.00,0) -- ++(0,-0.08) node[below] {$20$};
\draw (0,0.25) -- ++(-0.08,0) node[left] {$10^{-10}$};
\draw (0,1.50) -- ++(-0.08,0) node[left] {$10^{-5}$};
\draw (0,2.75) -- ++(-0.08,0) node[left] {$10^{0}$};
\draw plot[mark=*,mark size=0.7pt] coordinates {(0.000,2.909) (0.250,2.898) (0.500,2.856) (0.750,2.826) (1.000,2.815) (1.250,2.805) (1.500,2.787) (1.750,2.766) (2.000,2.742) (2.250,2.709) (2.500,2.609) (2.750,2.447) (3.000,2.430) (3.250,2.395) (3.500,2.274) (3.750,2.070) (4.000,1.843) (4.250,1.489) (4.500,0.830)};
\draw plot[mark=*,mark size=0.7pt] coordinates {(0.000,2.824) (0.250,2.793) (0.500,2.780) (0.750,2.779) (1.000,2.769) (1.250,2.758) (1.500,2.738) (1.750,2.721) (2.000,2.695) (2.250,2.663) (2.500,2.543) (2.750,2.477) (3.000,2.355) (3.250,2.246) (3.500,2.133) (3.750,1.990) (4.000,1.772) (4.250,1.380) (4.500,0.625)};
\draw plot[mark=*,mark size=0.7pt] coordinates {(0.000,2.842) (0.250,2.831) (0.500,2.765) (0.750,2.750) (1.000,2.727) (1.250,2.704) (1.500,2.684) (1.750,2.662) (2.000,2.619) (2.250,2.508) (2.500,2.447) (2.750,2.384) (3.000,2.371) (3.250,2.294) (3.500,2.024) (3.750,1.675) (4.000,1.150)};
\draw plot[mark=*,mark size=0.7pt] coordinates {(0.000,2.890) (0.250,2.847) (0.500,2.776) (0.750,2.740) (1.000,2.723) (1.250,2.714) (1.500,2.698) (1.750,2.675) (2.000,2.615) (2.250,2.562) (2.500,2.476) (2.750,2.406) (3.000,2.396) (3.250,2.271) (3.500,2.155) (3.750,2.012) (4.000,1.801) (4.250,1.429) (4.500,0.713)};
\draw plot[mark=*,mark size=0.7pt] coordinates {(0.000,2.865) (0.250,2.819) (0.500,2.752) (0.750,2.684) (1.000,2.654) (1.250,2.639) (1.500,2.593) (1.750,2.527) (2.000,2.377) (2.250,2.296) (2.500,2.135) (2.750,1.974) (3.000,1.736) (3.250,1.307) (3.500,0.479)};
\end{scope}
\end{tikzpicture}
\caption{Left: $\log A_{7,2}$ on the segment~\eqref{eq:segment}, and the chord between its endpoints (dashed). A log-convex function would be below the chord. Right: $F-F_{\rm min}$ along five descents from random points of the amplituhedron, for one random $Z$ with $(n,K)=(7,2)$. $F_{\rm min}$ is the lowest final value, and differences below $10^{-10}$ are not shown.}
\label{fig:positivity}
\end{figure}

\paragraph{Convexity.} For $K=1$ the amplitude is, up to a constant, the volume of a dual polytope~\cite{Arkani-Hamed:2017tmz}. For $K>1$, however, it is not known whether there is a similar formula~\cite{Mazzucchelli:2025cxc,Mazzucchelli:2025dual,Mazzucchelli:2026thesis}. We consider
\begin{align}\label{eq:dualvolume}
\Omega(Y)=\int d\mu(W)\,\frac{1}{\br{YW}^{K+4}}\ ,
\end{align}
where $\mu$ is a non-negative measure that does not depend on $Y$, and $\br{YW}$ is linear in the maximal minors of $Y$ and positive in the amplituhedron. If one row of $Y$ moves on a line, $Y(t)=(Y_1,\dots,Y_a+tV,\dots,Y_K)$, then $\br{YW}$ is linear in $t$. The integrand is therefore log-convex in $t$, and so is the integral. This implies
\begin{align}\label{eq:logconvex}
\Omega(Y(0))^2\le\Omega(Y(-t))\,\Omega(Y(t))\ .
\end{align}
The same holds with $e^{-\br{YW}}$ in place of the power. We have searched for violations over $Z$, $Y$ and $V$, and for $K=1$ there are none, as expected. For $K=2$, however, we do find some, and a simple example at $n=7$ is given by $Z_i=e_i$ for $i=1,\dots,6$, $Z_7=(-1,1,-1,1,-1,1)$, and
\begin{align}\label{eq:segment}
Y(t)=\begin{pmatrix}1&0&-\epsilon^2&-1&-3\epsilon^2&-2\\0&1&\epsilon&1+t&2\epsilon^2&1\end{pmatrix}\ ,\qquad \epsilon=\tfrac1{100}\ ,\quad |t|\le\tfrac15\ .
\end{align}
The maximal minors of $Z$ are all equal to one. The segment is inside the amplituhedron, since $Y(t)=C(t)Z$ where the $2\times7$ matrix $C(t)=(Y(t)-u\,Z_7\,|\,u)$, with $u=10^{-7}(-10,1)^T$, has positive maximal minors. The exact values of $A_{7,2}$ at $t=-\frac15,0,\frac15$ are rational numbers, approximately equal to $3.441\cdot10^9$, $5.435\cdot10^9$ and $7.427\cdot10^9$. The ratio of the left and right-hand sides of~\eqref{eq:logconvex} is $1.156$, see figure~\ref{fig:positivity}. We also find violations for $A_{8,2}$, $A_{8,3}$ and $A_{7,1}\star A_{7,1}$, with ratios $1.010$, $1.012$ and $1.018$. Thus, for each of these functions there are positive $Z$ for which a representation of the form~\eqref{eq:dualvolume} does not exist, although this does not exclude measures that are signed or depend on $Y$, or a pairing that is not linear in the minors of $Y$.

\paragraph{Minima.} Inside a polytope the dual volume, in a chart where the polytope is bounded, has a unique minimum, known as the Santal\'o point~\cite{Pavlov:2024santalo}. In general, in order to look for the minima of $\Omega$ one has to compensate its weight in $Y$. We choose a cyclic normalisation,
\begin{align}\label{eq:Fmin}
F(Y)=\log|\Omega(Y)|+\frac{K+4}{n}\sum_{i=1}^n\log|\br{Y\,i\,i{+}1\,i{+}2\,i{+}3}|\ .
\end{align}
This is a function on the Grassmannian, and a rescaling of the $Z_i$ changes it only by a constant. We have minimised it with a Newton method based on \code{gradient}, from five random starting points in the amplituhedron for each random $Z$. All the descents of table~\ref{tab:minima} converge, in most cases in less than $20$ steps, to a point with positive Hessian. For most $Z$ this point is the same for all the starting points, but for a few $Z$ there are two distinct local minima, already for $K=1$. For the $Z$ that are invariant under cyclic rotations up to a linear transformation, at $(n,K)=(7,2)$ and $(9,2)$, all the descents end at the cyclically symmetric point. Finally, there are cases in which most descents, or all of them, do not converge. At $(6,1)$ $F$ is almost flat in two directions, at $(8,3)$ and for the cyclic $Z$ at $(8,2)$ the descents run into spurious poles, and for $A_{7,1}\star A_{7,1}$ only $17$ of $50$ converge.

\begin{table}[t]
\centering
\small
\begin{tabular}{@{}lrrr@{}}
\toprule
 & matrices $Z$ & descents & $Z$ with several local minima\\
\midrule
$A_{7,1}$ & 400 & $2{,}000$ & 3\\
$A_{8,1}$ & 400 & $2{,}000$ & 2\\
$A_{7,2}$ & 300 & $1{,}500$ & 0\\
$A_{8,2}$ & 200 & $1{,}000$ & 5\\
$A_{9,2}$ & 60 & 300 & 0\\
\bottomrule
\end{tabular}
\caption{Local minima of $F$ for $\Omega=A_{n,K}$ at random positive $Z$, with five descents for each $Z$.}
\label{tab:minima}
\end{table}

\section{Conclusions}\label{sec:conclusions}

In this work we have presented \code{n4ne}, a library that evaluates all tree-level amplitudes, all one-loop integrands, their products with at most one loop and the four-point correlator at a numerical point of bosonised space. Its main ingredient is the determinant formula~\eqref{eq:product}, which reduces the product of two superamplitudes to linear algebra with the localised matrices of the on-shell diagrams.

We have then used the duality between amplitudes and correlators in two opposite directions. In the first one, the square of the tree-level amplitude determines the coefficients of the correlator up to eight loops, and provides a strong test of them up to thirteen. With the same method we have also verified the light-like limits of the five-point correlator of~\cite{Bargheer:2026mhv} that involve only trees and one-loop integrands. In the second one, the correlator determines numerically, within our ansatz, the individual trees and one-loop integrands up to ten points, up to rescalings and to the exchange of MHV and $\overline{\text{MHV}}$ at one loop. For this we had to assume cyclicity of the trees at nine and ten points, but not at eight. This supports the suggestion of~\cite{Heslop:2018zut} that the four-point correlator contains the information on all the amplitudes. It would be very interesting to find a proof of this statement, which would require a better understanding of the relations among products of Yangian invariants. In particular, why do the four relations at ten points all involve the same invariant?

The numerical experiments of section~\ref{sec:positivity} show that the same functions can also be used to test conjectures on the geometry of the amplituhedron. For example, three exact values of $A_{7,2}$ exclude a dual-volume formula of the form~\eqref{eq:dualvolume}.

A natural direction for future work is to go to higher loops. The one-loop integrands and their products are now available numerically beyond ten points, and could be used to study the two-loop amplitudes contained in the correlator. We have determined the combinations of two-loop leading singularities at eight points that appear on the planar cuts of eight propagators, but the composite cuts and the remaining freedom have yet to be studied. The products of one-loop integrands $\cL_{n,k_1}\star\cL_{n,k_2}$, which appear at the same order, can be evaluated with the same formula. Together with the two-loop integrands they would give two more light-like limits of the five-point correlator, on the pentagon at two loops and on the hexagon at three.

On the correlator side, do the $106$ four-dimensional relations at nine loops follow from a simple set of Gram conditions, and why do they first appear at thirteen points? It would also be interesting to see whether they can be used to simplify the expansion of the correlator.

Finally, the method applies to any quantity that can be written in terms of localised on-shell diagrams. An example is given by the amplituhedron-like geometries of~\cite{Dian:2021idl}, whose canonical forms are partial sums of the products considered here.

\section*{Acknowledgements}
We thank Paul Heslop for helpful discussions. This research was supported in part through the Maxwell computational resources operated at Deutsches Elektronen-Synchrotron DESY, Hamburg, Germany.

\appendix
\section{One-loop leading singularities}\label{app:oneloop}

In this appendix we give the coefficients $S_{b,i}$ of section~\ref{sec:oneloop} in the form that we evaluate. Consider a box $b=(a_1,a_2,a_3,a_4)$ and one of the two lines $\ell$ with $\br{\ell\,a_t}=0$ for $t=1,\dots,4$. These are found by solving the four linear conditions on the Pl\"ucker coordinates of $\ell$, which leaves a pencil $u+\rho\,v$, and then the quadratic condition that $u+\rho\,v$ is a line. We write
\begin{align}
S_{b,i}=J_b(\ell_i)\ R_{b,i}\ ,
\end{align}
where $J_b$ is the Jacobian of the cut conditions for the measure $\br{AB\,d^2A}\br{AB\,d^2B}$. If $V_1,V_2$ are any two twistors with $\br{ABV_1V_2}\neq0$, and $A(\rho)=A+\rho_1V_1+\rho_2V_2$, $B(\rho)=B+\rho_3V_1+\rho_4V_2$, then
\begin{align}
J_b=\frac{1}{\br{ABV_1V_2}^2}\,\det\left(\frac{\partial\br{A(\rho)B(\rho)\,a_t{-}1\,a_t}}{\partial\rho_s}\right)_{\!t,s=1,\dots,4}\Bigg|_{\rho=0}\ .
\end{align}
It satisfies~\eqref{eq:epsJ}, and $J_b^2=\det(a_sa_t)_{s,t=1,\dots,4}$ with $(a_sa_t)=\br{a_s{-}1\,a_s\,a_t{-}1\,a_t}$.

The leading singularity $R_{b,i}$ is a sum of terms of the form~\eqref{eq:terms}. Each of them is the product of a factor that comes from the relations among the points $\alpha_t$, and of one term from each of the four corners. The line $\ell$ meets $(z_{a_t-1}z_{a_t})$ in the point
\begin{align}
\alpha_t=\xi_t\,z_{a_t-1}+\eta_t\,z_{a_t}\ , \label{eq:alpha}
\end{align}
and we define the corresponding supertwistor with the same combination of the $\chi$'s. The corner between $a_t$ and $a_{t+1}$ contributes the terms of the tree amplitude
\begin{align}
A(\alpha_t,a_t,\dots,a_{t+1}{-}1,\alpha_{t+1})\ .
\end{align}
For a corner with a single particle there are two cases. Either $\ell$ passes through $z_{a_t}$, so that $\alpha_t=\alpha_{t+1}=z_{a_t}$, or it does not and it lies in the plane of $z_{a_t-1},z_{a_t},z_{a_t+1}$. The first factor is then one of the following.

\paragraph{No coincident points.} The four points satisfy two linear relations, $\sum_tp_{it}\,\alpha_t=0$ for $i=1,2$. If $\alpha_t=u_t\alpha_1+v_t\alpha_2$ for $t=3,4$, we can choose
\begin{align}
p=\begin{pmatrix}u_3&v_3&-1&0\\ u_4&v_4&0&-1\end{pmatrix}\ .
\end{align}
The two rows of $C$ are the coefficients of the external twistors in the two relations, which follow from~\eqref{eq:alpha}. The contribution is the residue of the form
\begin{align}
\frac1{{\rm vol}\,GL(1)^4}\prod_{t=1}^4\frac{d\xi_t}{\xi_t}\frac{d\eta_t}{\eta_t}\ \frac{d^{2\times4}p}{{\rm vol}\,GL(2)\,(12)(23)(34)(41)}\ \delta^{8|8}(C\cdot Z)\ ,
\end{align}
where $(st)$ are the $2\times2$ minors of $p$ and the four $GL(1)$'s rescale the points $\alpha_t$. The bosonic delta functions fix all the variables. Their Jacobian contains a factor $J_b$, which cancels the one in $S_{b,i}$, and the result is
\begin{align}
J_b\,s=-\frac{1}{(12)(23)(34)(41)\,\prod_{t=1}^4\xi_t\,\eta_t}=-\frac{1}{u_3\,v_4\,(u_3v_4-u_4v_3)\,\prod_{t=1}^4\xi_t\,\eta_t}\ .
\end{align}
This holds in particular for the two solutions of the four-mass box.

\paragraph{One pair of coincident points.} Let $\ell$ pass through $z_{a_t}$, which is the only particle of its corner. Then the factor is the $R$-invariant
\begin{align}
[a_t\ \ a_{t+2}{-}1\ \ a_{t+2}\ \ a_{t+3}{-}1\ \ a_{t+3}]\ ,
\end{align}
with $t$ understood modulo $4$.

\paragraph{Two pairs of coincident points.} The factor is equal to one, and there are no rows.

\paragraph{Signs.} In the last two cases $R_{b,i}$ has a further sign $-1$ if the first corner on whose particle $\ell$ passes is the second or the fourth, i.e., $t=2$ or $t=4$, with $a_1<a_2<a_3<a_4$. The reason is that the product of the four corners is cyclic, while $J_b$ changes sign under a cyclic permutation of the four propagators. The relations~\eqref{eq:triple} on the triple cuts are violated without these signs. The overall sign is fixed by the MHV integrand, which in our convention is
\begin{align}
\cL_{n,0}=\sum_{3\le i<j\le n}\frac{\br{AB\,(1\,i{-}1\,i)\cap(1\,j{-}1\,j)}^2}{\br{AB\,1\,i{-}1}\br{AB\,i{-}1\,i}\br{AB\,i\,1}\br{AB\,1\,j{-}1}\br{AB\,j{-}1\,j}\br{AB\,j\,1}}\ ,
\end{align}
the expression found in~\cite{Arkani-Hamed:2010zjl}. With this choice~\eqref{eq:LL1} holds as written.

\section{The sum over labellings}\label{app:labellings}

To compute the sum over the $N!$ labellings in~\eqref{eq:F} at a generic point, let $e_{uv}$ be the exponent of the factor that the $f$-graph associates to the pair of vertices $u,v$, i.e., $-1$ for a denominator edge and the multiplicity for a numerator edge. We need
\begin{align}
\Sigma_G=\sum_{\sigma\in S_N}\ \prod_{u<v}\big(x^2_{\sigma_u\sigma_v}\big)^{e_{uv}}\ .
\end{align}
Fix an order $v_1,\dots,v_N$ of the vertices and assign the labels in this order. After $m$ steps, let $U$ be the set of the $m$ labels used so far, and let the frontier $\mathcal B_m\subset\{v_1,\dots,v_m\}$ be the set of vertices with a nonzero exponent, i.e., a denominator or a numerator edge, towards at least one of $v_{m+1},\dots,v_N$. The factors that are still missing depend only on $U$ and on the labels $\beta$ of the vertices in $\mathcal B_m$. We therefore store, for each pair $(U,\beta)$, the sum $T_m(U,\beta)$ of the products of the factors collected so far. The next step is
\begin{align}
T_{m+1}(U\cup\{l\},\beta')=\sum\ T_m(U,\beta)\ \prod_{u\in\mathcal B_m}\big(x^2_{\beta_u\,l}\big)^{e_{u\,v_{m+1}}}\ ,
\end{align}
where the sum is over all the $(U,\beta)$ and the new label $l\notin U$ that lead to the same configuration on the left-hand side. The result is $\Sigma_G=T_N$. At step $m$ there are at most
\begin{align}
\binom Nm\,\frac{m!}{(m-|\mathcal B_m|)!}
\end{align}
configurations. The size of the frontier depends on the order of the vertices. In practice we choose the best of a number of orders generated by a randomised greedy algorithm. The result is divided by $|\Aut(G)|$ at the end.

For the light-like limits we proceed differently. The sum runs over the $n$-cycles of $D(G)$, which we enumerate with a depth-first search. For each cycle we take the $2n$ traversals and the $\ell!$ assignments of the free points to the remaining vertices. An automorphism of $G$ maps a labelling to one with the same monomial, so that by keeping every monomial once we have already divided by $|\Aut(G)|$.

For the calculations of section~\ref{sec:n1617}, with $\ell=0$, the products of about $25$ factors are computed as sums of discrete logarithms in the prime field, and the $f$-graphs with the same denominator share the search. We have implemented this both for CPUs and for GPUs. At seventeen points the evaluation of the correlator took $1.5$ hours on two NVIDIA H100 cards, and that of the amplitudes $2.3$ hours on a node with two AMD EPYC processors.

\section{Counting rational Yangian invariants}\label{app:invariants}

In section~\ref{sec:extraction} we need a basis of the rational Yangian invariants with $4k$ fermionic degree. We start from the positroid cells of dimension $4k$ in ${\rm Gr}(k,n)$~\cite{Arkani-Hamed:2012zlh}, and keep those on which the equations $C\cdot z=0$ have a solution for generic $z$. If the solution is unique, the residue is a rational function. If there are two solutions, it contains a square root, and only the sum over the two is rational. The support of a cell is determined at a random point of the cell. We evaluate these functions at random points and determine the number of independent ones, which gives a lower bound on the dimension of the space that they span. (At ten points and $k=3$ a subset is sufficient.)

The upper bound comes from the residue theorem. For every cell of dimension $4k+1$, the sum of the residues on its boundary cells of dimension $4k$ vanishes~\cite{Arkani-Hamed:2012zlh}, with signs~\cite{Olson:2014pfa} that we do not need to know: we count the rank of these relations modulo $2$, which is at most their rank over the rationals. The number of cells minus this rank is thus an upper bound, and the two bounds agree in all the cases of table~\ref{tab:invariants}. At eight points the $178$ cells are $176$ with one solution and the two four-mass boxes. The spaces for the remaining values of $k$ are related to these by parity, and those with $k=1$ are spanned by $\binom{n-1}4$ $R$-invariants.

\begin{table}[t]
\centering
\begin{tabular}{@{}rrrrr@{}}
\toprule
$n$ & $k$ & cells with support & rank of the relations mod 2 & rational invariants\\
\midrule
7 & 2 & 21 & 6 & 15\\
8 & 2 & 178 & 75 & 103\\
9 & 2, 3 & 960 & 488 & 472\\
10 & 2 & $3{,}905$ & $2{,}231$ & $1{,}674$\\
10 & 3 & $9{,}120$ & $5{,}339$ & $3{,}781$\\
\bottomrule
\end{tabular}
\caption{The number of independent rational Yangian invariants.}
\label{tab:invariants}
\end{table}

The invariants that are symmetric under cyclic rotations form smaller spaces, whose dimensions follow in the same way, by identifying the cells related by rotations, and are given in table~\ref{tab:extraction}.

The four relations among products at ten points described in section~\ref{sec:trees} involve an invariant $u$ which is even under reflections, and which in our basis is a combination of $136$ of the $206$ even invariants with $k=3$. The four $w_i$ come from three cells. In terms of the numbers $f(i)-i$, where $f$ is the decorated permutation of the cell, these are
\begin{align}
0003333666\ ,\qquad 0033342663\ ,\qquad 0033423663\ .
\end{align}
The zeros are vanishing columns. The cyclic sums of the first and of the third, made symmetric under reflections, give two of the $w_i$, and those of the second the other two, one even and one odd under reflections. The product of $u$ with the residue of each of these cells vanishes separately.

\section{Four-dimensional relations at nine loops}\label{app:gram}

\paragraph{Why the relations need special kinematics.} Consider the light-like limit of a labelled $f$-graph, and assume that the $x_{ab}^2$ of the non-adjacent points are independent. The exponent of each $x^2_{ab}$ determines whether $(ab)$ is a denominator edge and the multiplicity of $(ab)$ as a numerator edge, because no pair is both. The monomial thus determines the labelled graph. Hence the limits of different $f$-graphs do not have monomials in common, and are linearly independent unless they vanish. The same argument holds before the limit.

In $D$ dimensions the $x^2_{ab}$ of thirteen points satisfy Gram conditions for $D\le10$, since the matrix of the $x^2_{ab}$ has rank at most $D+2$. We have evaluated all the $f$-graphs in the relations on random light-like polygons with thirteen edges in $D=4,\dots,12$ dimensions. In $D=4$ all $106$ relations hold, while in $D\ge5$ no combination of them does.

\paragraph{Before the limit.} A linear relation among the $f$-graphs $f_G$ at generic four-dimensional points implies one among their light-like limits. We can therefore look for them in the space of dimension $110$ spanned by the $106$ relations and by the four $f$-graphs without a Hamiltonian cycle. We have evaluated all the $30{,}918$ $f$-graphs that appear in it at six random four-dimensional points, with the algorithm of appendix~\ref{app:labellings}. The result is a space of $106$ relations. For $105$ elements of the basis the relation among the limits holds without any change. In the last one a non-Hamiltonian graph, which the limit does not see, has to be added, with coefficient $-16$. The four non-Hamiltonian graphs are linearly independent in four dimensions, and at a five-dimensional point none of the relations holds.

That there are at most $106$ relations follows from the ranks of these matrices modulo a prime. That there are exactly $106$ relies on the evaluation at random points and on the reconstruction of the coefficients from their values modulo two primes, and is therefore a numerical result. Both statements refer to the $42{,}979$ $f$-graphs of the published nine-loop data~\cite{Bourjaily:2016evz,Bourjaily:2025iad}. However, we have not identified which Gram conditions generate the relations, nor why they first appear at thirteen points.

\section{What a calculation modulo a prime can prove}\label{app:modp}

With the exception of the floating-point calculations of section~\ref{sec:positivity}, the numerical results of this paper are obtained in exact arithmetic modulo a prime $p$, mostly close to $2^{31}$.

\paragraph{Ranks.} The rank of a matrix with rational entries does not increase when it is reduced modulo $p$, provided that $p$ does not divide the denominators. Therefore, if some functions with rational coefficients are linearly independent when evaluated at random points modulo $p$, they are linearly independent. The maximal ranks in table~\ref{tab:rank}, and the independence of the products of cyclic invariants at eight and nine points in table~\ref{tab:extraction}, are statements of this type. On the other hand, a rank that is smaller than expected modulo $p$ is not a proof that there is a relation over the rationals. In these cases we have reconstructed the relation with rational coefficients where possible, compared it between different primes, and evaluated it at new points.

\paragraph{Identities.} An identity between two rational functions can be tested at random points. If it is false, and the numerator of the difference is a polynomial of total degree $d$ that does not vanish modulo $p$, the probability that the difference vanishes at a random point is at most $d/p$~\cite{Schwartz:1980,Zippel:1979}. In the seventeen-point test of section~\ref{sec:n1617} we can apply this to the difference between the correct correlator and one with some wrong coefficients. In the maximal limit it has weight zero, and it becomes a polynomial after multiplication by the $n(n-3)/2$ distances $x_{ab}^2$ between non-adjacent points, each of degree four in the twistors. Hence $d=2n(n-3)=476$. For each prime we use two independent points, and the probability that a given wrong set of coefficients passes the test is at most $(476/p)^2\simeq5\cdot10^{-14}$, provided that its maximal limit differs from the correct one modulo $p$. As discussed in section~\ref{sec:n1617}, there are combinations of coefficients for which this is not the case, and the bound does not cover errors in the programs. Note that the points were taken to be the same integers for the two primes, so that the second prime excludes a failure that occurs only modulo one of them, but does not provide a further independent factor.

\paragraph{Extraction of the amplitudes.} The results of section~\ref{sec:extraction} combine the two cases. The independence of the products and the uniqueness of the linear systems hold over the rationals when the ranks are maximal. The existence of the solution, and the uniqueness in the cases where the products have relations, are numerical statements for the primes that we have used.

\bibliographystyle{JHEP}
\bibliography{refs}

\end{document}